\PassOptionsToPackage{dvipsnames}{xcolor}
\documentclass{optica-article}

\journal{opticajournal}
\articletype{Research Article}

\usepackage{bm,mathtools}
\usepackage{booktabs}
\usepackage{siunitx}
\usepackage{subcaption}
\usepackage{enumitem}
\usepackage{placeins}
\usepackage[capitalize,nameinlink]{cleveref}
\usepackage{lineno}

\hypersetup{
  colorlinks=true,
  linkcolor=MidnightBlue,
  citecolor=ForestGreen,
  urlcolor=MidnightBlue,
  pdftitle={Laser Background Suppression in High-NA Resonant Dark-Field Microscopy through Controlled Pupil Underfilling},
  pdfauthor={Fabian Maier et al.}
}
\begin{document}

\title{Laser Background Suppression in High-NA Resonant Dark-Field Microscopy through Controlled Pupil Underfilling}

\author{Fabian Maier\authormark{1*}, Martin Kernbach\authormark{1}, and Andreas W. Schell\authormark{1+}}
\address{\authormark{1}Division of Light-Matter Interaction, Institute of Semiconductor and Solid State Physics, Johannes Kepler University Linz, Altenberger Strasse 69, 4040 Linz, Austria}
\email{\authormark{*}\textbf{fabian.maier.uni@gmail.com}}
\email{\authormark{+}\textbf{andreas.schell@jku.at}}

\begin{abstract*}
Resonant spectroscopy of solid-state quantum emitters typically requires rejection of laser light at the same wavelength as the desired optical signal. Polarization-based confocal dark-field microscopy addresses this problem by employing crossed polarizations for excitation and detection. At high numerical aperture, however, part of the excitation laser light is converted into the nominally dark detection polarization and therefore limits laser rejection. Here we develop an end-to-end vectorial model that tracks the excitation laser through the complete high-NA resonant dark-field microscope. The model reproduces the background and identifies high-angle plane-wave components from the outer objective pupil as its dominant source. Guided by the model, we introduce geometric laser suppression by controlled decollimation of the excitation beam. In the optimal operating regime, the objective pupil is underfilled, reducing the effective excitation numerical aperture and suppressing the generation of cross-polarized background before fiber filtering. Experiments with gold nanorods on glass support the predicted operating regime and show an approximately one-order-of-magnitude increase in the fitted peak-to-background ratio with multimode-fiber detection in the present alignment. These results provide a practical route to more robust resonant dark-field operation and a quantitative framework for optimizing high-NA crossed-polarization microscopes.
\end{abstract*}

\section{Introduction}
\label{sec:introduction}

Resonant optical excitation is central to coherent spectroscopy of quantum emitters and to the generation of highly indistinguishable single photons from solid-state systems. In semiconductor quantum dots, resonant and near-resonant driving can access narrow optical transitions, reduce excitation-time jitter, and enable photon emission approaching the transform limit \cite{Prechtel2013,Kuhlmann2015,Wang2016,Senellart2017}. More broadly, resonant optical excitation is a recurring requirement in quantum photonics, where emitted photons must be stable in frequency, spatial mode, and temporal waveform in order to interfere with other photons or interface with atomic or solid-state resonances \cite{Kroh2019,Senellart2017}.

The experimental difficulty is immediate: under resonant excitation, the desired signal is emitted at the same wavelength as the excitation laser. Even weak reflections from optics or the sample interface can overwhelm fluorescence or resonant scattering from a single nanoscale emitter. Polarization-based confocal dark-field microscopy addresses this problem by combining crossed polarization optics with fiber-based spatial filtering. The excitation laser is prepared in one linear polarization, the detection path transmits the orthogonal polarization, and the detection fiber acts as a confocal pinhole. This approach has enabled stable resonance-fluorescence detection from single semiconductor quantum dots with laser suppression at the level required for single-photon experiments \cite{Kuhlmann2013,Kuhlmann2015}.

This simple polarizer-and-fiber-filtering picture becomes incomplete once the excitation laser is focused onto, and recollected from, the sample with a high-numerical-aperture (NA) objective. The residual background is then no longer determined by polarizer extinction alone and is not captured by a scalar or paraxial description. Each plane-wave component in the angular-spectrum representation of the focused beam after the objective must remain transverse to its own wavevector. After reflection at the sample interface, its local $s$- and $p$-polarized field components acquire angle-dependent Fresnel coefficients in a basis that varies across the angular spectrum. Their coherent recombination therefore produces a finite $y$-polarized field in the crossed detection channel even for a nominally pure $x$-polarized input \cite{RichardsWolf1959,Mansuripur1991,Wu2019}. Related work in confocal reflection microscopy has shown that reflection-induced cross-polarized fields can occupy higher-order spatial modes and can consequently be rejected by centered single-mode-fiber detection \cite{Benelajla2021,Steindl2023}. Here we address the complementary high-NA problem: the intrinsic cross-polarized background generated by the complete objective--interface--objective round trip of the excitation laser.

We approach this problem in three steps. First, we formulate an end-to-end vectorial round-trip model that tracks the excitation laser through the complete microscope and hence predicts the field accepted by either a single-mode fiber (SMF) or a multimode fiber (MMF). The model combines vector angular-spectrum propagation, Richards--Wolf focusing, local Fresnel reflection, a numerically matched focus-to-pupil collection map, Jones polarization optics, and fiber detection. All of these stages share a Cartesian fast Fourier transform (FFT) representation with explicitly matched pupil- and focal-plane sampling and normalization. Complementing published complex-field calculations of vectorial propagation, high-NA focal fields, and camera-image formation \cite{Leutenegger2006,HerreraQuintoSu2022,SongHeYuan2025,Hitzelhammer2024}, our end-to-end model makes the complex vector field available at each experimentally relevant plane in the modeled optical chain, enabling alignment diagnostics and polarization-resolved troubleshooting in addition to predicting the final detected intensity.

Within this framework, completing the optical round trip requires the focal field reflected at the sample interface to be collected through the objective into its return pupil. Earlier work has reconstructed pupil fields from prescribed focal fields using several inverse high-NA focusing formulations \cite{Kant2000,Foreman2008,JahnBokor2013,Chen2016,Borne2019,Zang2022}; classical high-NA calculations have also propagated fields through focus, reflection, and the return objective \cite{Mansuripur1991,Kim2018,Wu2019}. In our end-to-end implementation, the physical backward-traveling field produced by Fresnel reflection is collected on matched Cartesian grids using the Hilbert-space adjoint of the backward Richards--Wolf pupil-to-focus map, defined with optical-power inner products. This operation converts the already-reflected focal field into the admitted Debye-pupil field. The prescribed radial map and return lens phase then give the physical return-pupil field, such that propagation through the rest of the microscope can be calculated.

Second, the model identifies a practical suppression mechanism. Controlled defocusing by positive detuning of the excitation telescope underfills the objective pupil, lowers the effective excitation NA, and suppresses the high-angle plane-wave components that generate the cross-polarized background.

Third, we test the predicted operating regime at the vacuum wavelength $\lambda_0=\SI{785}{\nano\metre}$ using gold nanorods (AuNRs) on glass as stable room-temperature coherent scatterers. 

Derivations, implementation conventions, and numerical self-consistency tests are collected in the Supplementary Information.

\section{Experimental setup and operating parameters}
\label{sec:setup}

\begin{figure}[t]
  \centering
  \includegraphics[width=0.9\textwidth]{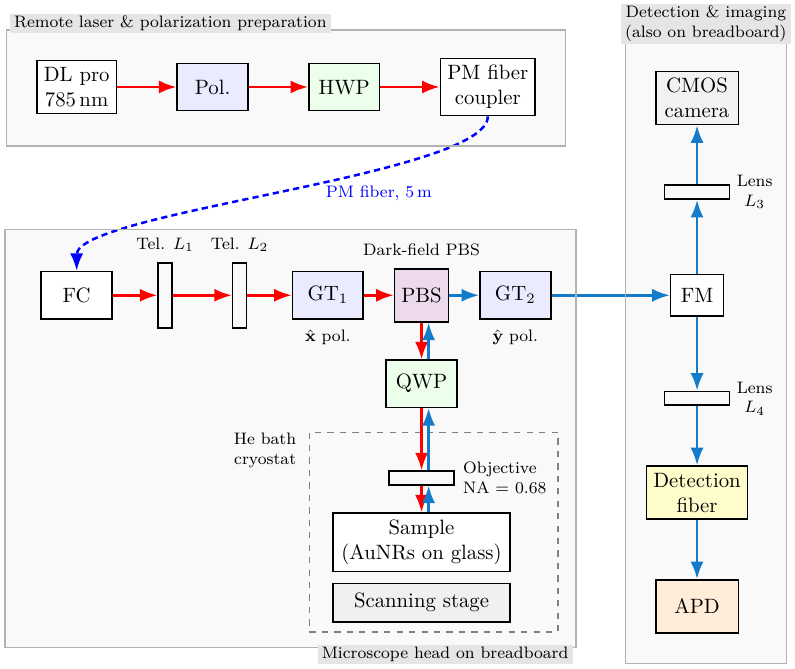}
  \caption{Experimental configuration of the polarization-based confocal dark-field microscope. DL pro, \SI{785}{\nano\metre} diode laser; Pol., linear polarizer; HWP, half-wave plate; PM, polarization-maintaining fiber; FC, fiber collimator; L$_1$ and L$_2$, lenses of the adjustable excitation telescope; GT$_1$ and GT$_2$, Glan--Taylor polarizers; PBS, polarizing beam splitter; QWP, quarter-wave plate; FM, flip mirror; CMOS, camera; APD, avalanche photodiode; L$_3$, camera lens; L$_4$, fiber-coupling lens. Red and blue paths denote excitation and return/detection propagation, respectively. The platform is cryostat compatible, whereas the AuNR measurements reported here were performed at room temperature. Distances and optical-element sizes are not to scale.}
  \label{fig:setup-schematic}
\end{figure}

To connect the vectorial background problem to the apparatus in which it arises, we first specify the optical path and operating parameters. \Cref{fig:setup-schematic} depicts the polarization-based confocal dark-field microscope used in this work. We adopt a fixed right-handed laboratory frame $(x,y,z)$, with $x,y$ transverse to the microscope optical axis $z$ and Cartesian unit vectors $\hat{\mathbf{x}},\hat{\mathbf{y}},\hat{\mathbf{z}}$. A polarization-maintaining delivery fiber and fiber collimator prepare the input beam. The incident laser polarization is prepared along $\hat{\mathbf{x}}$, while the crossed detection channel transmits $\hat{\mathbf{y}}$. Two lenses $L_1$ and $L_2$ with focal lengths $f_1=f_2=\SI{25.4}{\milli\metre}$ form the adjustable excitation telescope.

\newpage

\noindent A Glan--Taylor polarizer (GT$_1$) cleans the incident polarization before a polarizing beam splitter (PBS) directs the $x$-polarized field toward the objective. A quarter-wave plate compensates residual birefringence and sets the dark-field operating point. The objective is a molded-glass aspheric lens (Thorlabs 354330-B; nominal effective focal length \SI{3.1}{\milli\metre}), operated in air. We represent it by a centered Richards--Wolf map supplemented by the radial pupil mapping and nominal lens phase obtained from the manufacturer's aspheric prescription. At \SI{785}{\nano\metre}, this gives a physical paraxial focal length of about \SI{3.095}{\milli\metre} and a marginal $\mathrm{NA}\simeq0.68$.
This representation preserves the rotational symmetry and objective-admitted angular spectrum relevant to the cross-polarized background, while manufacturing errors, misalignment, and coating-dependent transmission remain possible sources of quantitative discrepancy beyond the nominal focal-region model \cite{Panneton2016}.

The objective focuses the excitation laser onto the AuNR sample. The return field reflected at the sample interface retraces the objective and polarization optics. At the PBS, the dominant co-polarized field is blocked, while the cross-polarized field passes through GT$_2$ into the detection arm. A flip mirror selects either a camera branch, used to image the cross-polarized background, or a fiber-coupling branch followed by an avalanche photodiode. The camera branch uses a final lens $L_3$ with $f_3=\SI{200}{\milli\metre}$ and a monochrome CMOS camera (Thorlabs CS165MU/M). The fiber branch can be configured with either an SMF or an MMF. In the configurations modeled here, the final fiber coupling lens has focal length $\SI{25}{\milli\metre}$ for the SMF and $\SI{200}{\milli\metre}$ for the MMF. The proof-of-principle measurements reported below use an MMF with nominal core diameter $\SI{62.5}{\micro\metre}$.

The fiber facet is optically conjugate to the objective focal region, allowing the guided mode or finite core to act as a confocal pinhole. The detected background is therefore determined not only by nominal polarizer extinction but also by the vector field generated during the round trip and by its acceptance at the fiber.

The excitation-telescope spacing provides the principal experimental control of the beam collimation and objective-pupil filling; we parameterize it by
\begin{equation}
  \Delta d=D-(f_1+f_2),
  \label{eq:delta-d-definition}
\end{equation}
where $D$ is the lens separation. The reference setting $\Delta d=0$ produces an approximately collimated output beam. Positive detuning ($\Delta d>0$) produces a converging wavefront after the telescope and, near the suppression minimum, an underfilled objective pupil. Negative detuning produces a divergent wavefront and maintains a filled or overfilled pupil. The same definition is used in simulation and experiment.
The AuNRs (average length of $\SI{130}{\nano\metre}$ and diameter $\SI{40}{\nano\metre}$) are deposited on a glass substrate. They serve as test scatterers for comparing the admitted background and an operational fitted peak-to-background ratio as the telescope setting is varied.
\section{Physical origin of the intrinsic cross-polarized background}
\label{sec:origin}

We first conceptually distinguish the cross-polarized background from the AuNR response. We define the \emph{intrinsic cross-polarized background} as the $y$-polarized return field generated by the objective--interface--objective round trip of the excitation laser before any localized scatterer contributes. In a scalar model, specular reflection from a planar sample preserves the incident polarization and the crossed detection polarizer perfectly rejects the excitation laser. At high NA, however, two coupled vector effects invalidate this picture: the objective rotates the polarization basis across the converging angular spectrum, and the interface reflects each plane-wave component in its own local $s$--$p$ basis.

For one such incident plane-wave component, let $\theta$ be its polar angle from $+z$ and $\phi$ its azimuth from $+x$ toward $+y$. Define the incident and reflected wavevectors
\begin{align}
  \mathbf{k}^{+}&=k(\sin\theta\cos\phi,\,\sin\theta\sin\phi,\,\cos\theta)^{\mathsf T},\nonumber\\
  \mathbf{k}^{-}&=k(\sin\theta\cos\phi,\,\sin\theta\sin\phi,\,-\cos\theta)^{\mathsf T},
  \label{eq:kplus-kminus}
\end{align}
where $k=2\pi n_1/\lambda_0$ in the incident medium of refractive index $n_1$, and $\mathsf T$ denotes transpose. A convenient local polarization basis is
\begin{align}
  \hat{\mathbf{s}}&=(-\sin\phi,\cos\phi,0)^{\mathsf T},\nonumber\\
  \hat{\mathbf{p}}^{+}&=(\cos\theta\cos\phi,\cos\theta\sin\phi,-\sin\theta)^{\mathsf T},\nonumber\\
  \hat{\mathbf{p}}^{-}&=(-\cos\theta\cos\phi,-\cos\theta\sin\phi,-\sin\theta)^{\mathsf T}.
  \label{eq:local-sp-basis}
\end{align}

\begin{figure}[!htbp]
  \centering
  \includegraphics[width=0.85\textwidth]{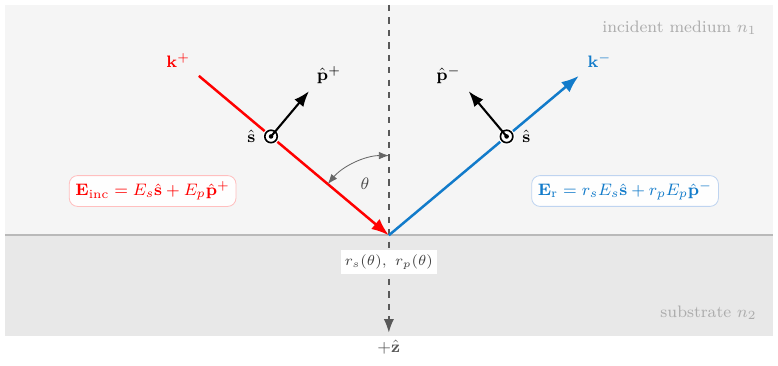}
  \caption{Incident and reflected wavevectors and their local Fresnel bases for the representative slice $\phi=0$. The laboratory $+z$ direction points toward the sample. The common $s$ basis points along $+y$, out of the drawing plane, while $\hat{\mathbf{p}}^{+}$ and $\hat{\mathbf{p}}^{-}$ are defined by \cref{eq:local-sp-basis}.}
  \label{fig:fresnel-basis}
\end{figure}

The vectors in \cref{eq:kplus-kminus,eq:local-sp-basis} are shown for the representative meridional slice $\phi=0$ in \cref{fig:fresnel-basis}. The $s$ direction then points out of the drawing plane, while $\hat{\mathbf{p}}^{+}$ and $\hat{\mathbf{p}}^{-}$ remain in the incident and reflected meridional planes.

For an input field polarized along $\hat{\mathbf{x}}$, the Richards--Wolf objective map gives, for each $(\theta,\phi)$, a focal plane-wave polarization proportional to $-\sin\phi\,\hat{\mathbf{s}}+\cos\phi\,\hat{\mathbf{p}}^{+}$ apart from the scalar aplanatic weight; the corresponding derivation is given in the Supplementary Information. Fresnel reflection therefore produces
\begin{equation}
  \mathbf{E}_{\mathrm r}(\theta,\phi)
  \propto-r_s(\theta)\sin\phi\,\hat{\mathbf{s}}
  +r_p(\theta)\cos\phi\,\hat{\mathbf{p}}^{-},
  \label{eq:local-reflected-field}
\end{equation}
where $\mathbf{E}_{\mathrm r}$ is the reflected plane-wave amplitude and $r_s,r_p$ are the local Fresnel amplitude reflection coefficients. Projection onto the crossed laboratory polarization gives
\begin{equation}
  E_{\mathrm r,y}(\theta,\phi)
  \propto-\left[r_s(\theta)+r_p(\theta)\cos\theta\right]
  \sin\phi\cos\phi.
  \label{eq:cross-polarized-angular-component}
\end{equation}
This is the crossed component of the reflected focal angular spectrum. In the end-to-end model described below, the complete reflected vector field is collected by the objective and propagated through the detection arm.

The relative plus sign between the $r_s$ and $r_p$ terms in \cref{eq:cross-polarized-angular-component} follows from the reflected-$p$ basis in \cref{eq:local-sp-basis}. %
At normal incidence this radial coefficient vanishes because $r_p(0)=-r_s(0)$ in this convention. Its magnitude becomes finite toward the outer pupil, so high-angle plane-wave components dominate the cross-polarized field. The angular factor $\sin\phi\cos\phi=\tfrac12\sin(2\phi)$ is quadrupolar. Coherent recombination therefore produces a four-lobed intensity distribution with a central node \cite{Novotny2001}, which we call the \emph{cloverleaf background}.

The same $\sin(2\phi)$ factor that produces the four-lobed intensity pattern also fixes the complex phase of the background: adjacent cloverleaf lobes differ in phase by $\pi$, whereas diametrically opposite lobes are in phase, as shown in \cref{fig:cloverleaf-phase}. In the microscope, the camera plane and fiber facet are conjugate to the objective focal region, so this sign-alternating field is projected onto the detection-fiber modes. Its phase, rather than the central intensity node alone, therefore controls fiber coupling. In an ideal rotationally symmetric system, the fundamental mode of a centered SMF is azimuthally symmetric and hence weights the four cloverleaf lobes equally in the complex field overlap. Their alternating signs then produce equal and opposite coupling amplitudes that cancel pairwise. This cancellation appears explicitly in the background coupling amplitude $a_{\mathrm{bg}}$:
\begin{equation}
  a_{\mathrm{bg}}\propto
  \int_0^{\infty}u_0^{*}(r)g(r)r\,\mathrm{d} r
  \int_0^{2\pi}\sin(2\phi)\,\mathrm{d}\phi=0,
  \label{eq:smf-cloverleaf-cancellation}
\end{equation}
where $(r,\phi)$ are polar coordinates in the fiber-facet plane, $u_0(r)$ is the centered azimuthally symmetric fundamental fiber mode, $g(r)$ is the cloverleaf radial envelope, and an asterisk denotes complex conjugation. Thus the ideal SMF coupling vanishes through cancellation in the complex overlap integral, not merely because the intensity distribution has a central node.
However, aberrations, sample tilt, imperfect retarders, fiber decentering, etc.~can break this exact symmetry and produce finite SMF coupling in a real laboratory setup.

\begin{figure}[t]
  \centering
  \includegraphics[width=0.5\linewidth]{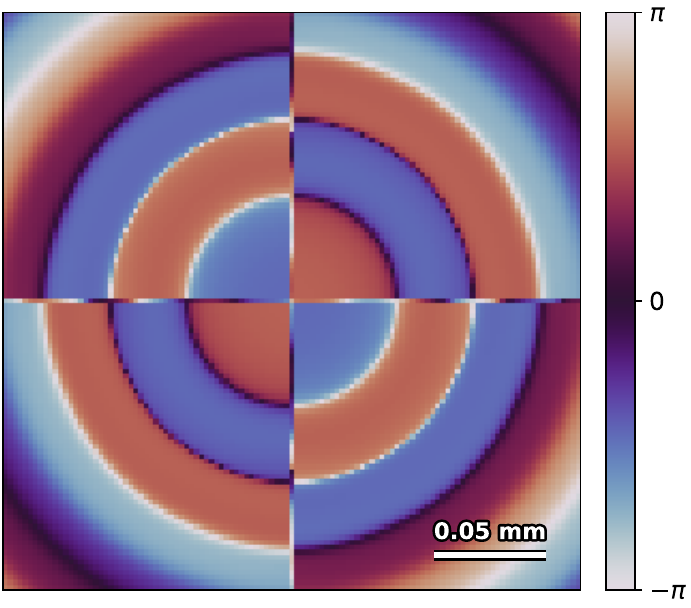}
  \caption{Simulated relative phase of the cloverleaf background: adjacent lobes differ by $\pi$, whereas diametrically opposite lobes are in phase.}
  \label{fig:cloverleaf-phase}
\end{figure}

\begin{figure}[t]
  \centering
    \includegraphics[width=0.95\textwidth]{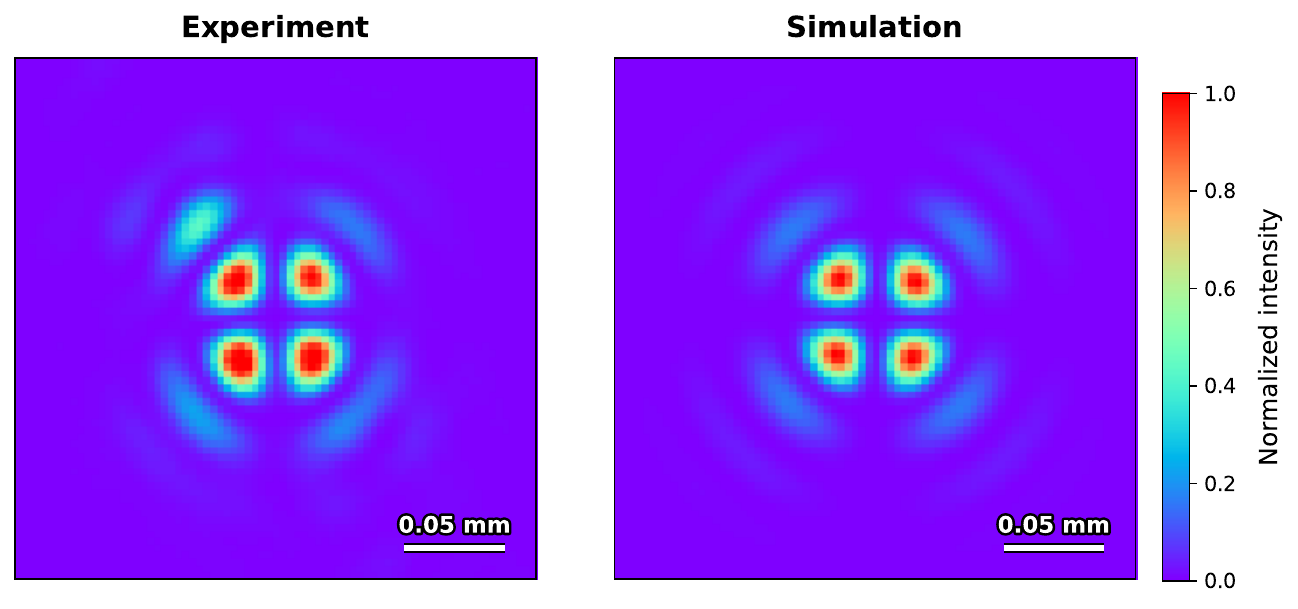}
  \caption{Intrinsic cross-polarized cloverleaf background near the nominal collimated reference setting at the camera plane. The measured camera image (left) was recorded at nominal $\Delta d=0$; the image-calibrated vectorial simulation (right) includes the complete objective--glass-interface--objective round trip and the camera-branch imaging optics. Both intensities are normalized independently and displayed on the \SI{3.45}{\micro\metre} camera-pixel grid after camera-pixel integration and fixed spatial registration; no additional spatial smoothing is applied. The simulation reproduces the four-lobed topology, central node, inner-lobe radius, and radial rings.}
  \label{fig:cloverleaf-comparison}
\end{figure}

\newpage
The measured and simulated cross-polarized cloverleaf backgrounds at the camera plane are compared in \cref{fig:cloverleaf-comparison}. For this comparison, two simulation parameters are calibrated against the measured image: an effective telescope detuning $\Delta d_{\mathrm{eff}}$ and the camera-plane offset $z_{\mathrm{cam}}$ from the geometric focus of the camera lens. For each trial value of $\Delta d_{\mathrm{eff}}$, the sample position $z_{\mathrm{s}}$ relative to the paraxial objective focus is determined independently by maximizing the modeled forward axial Poynting flux through a centered disk of radius $r_{\mathrm{sig}}=\SI{100}{\nano\metre}$. The calibration maximizes the mean-subtracted correlation between the square roots of the independently normalized simulated intensity and the fourfold-averaged experimental intensity, with the image registration held fixed. This procedure yields the rounded values $\Delta d_{\mathrm{eff}}=\SI{0.184}{\milli\metre}$, $z_{\mathrm{s}}=\SI{-6.33}{\micro\metre}$, and $z_{\mathrm{cam}}=\SI{8.10}{\milli\metre}$. After integration onto the physical camera-pixel grid, the model reproduces the central node, inner-lobe radius, and radial rings in addition to the quadrupolar topology. The remaining quadrant asymmetry and weak outer-ring differences are consistent with residual aberrations and other experimental imperfections absent from the nominal centered model. Because $\Delta d_{\mathrm{eff}}$ and $z_{\mathrm{cam}}$ are inferred from this image, the comparison is a calibrated spatial-consistency check rather than a parameter-free prediction. We next describe the propagation chain that generates this field and carries it to the fiber detectors.

\section{End-to-end vectorial round-trip model}
\label{sec:model}

\begin{figure}[t]
  \centering
  \includegraphics[width=\textwidth]{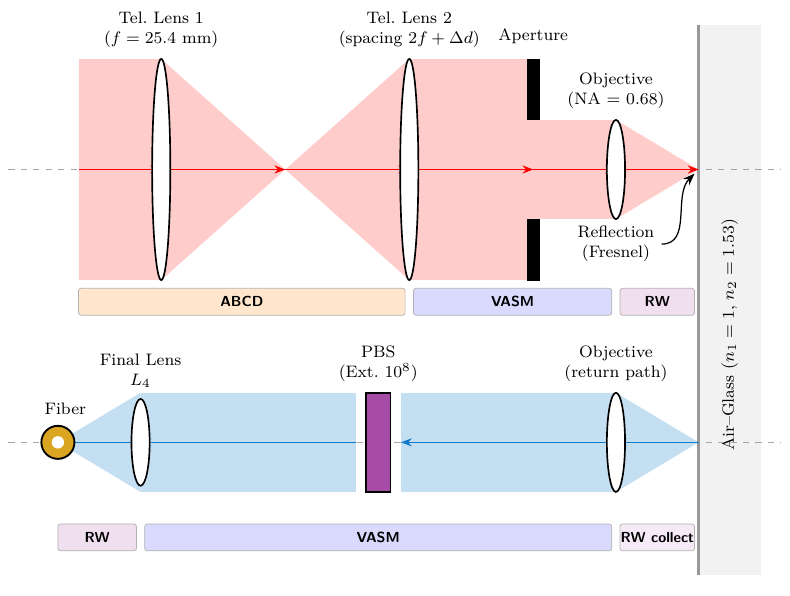}
  \caption{End-to-end simulation architecture. The forward path is shown in red (left to right) and the return path below in blue (right to left). ABCD denotes the Gaussian-beam telescope model; VASM, vector angular-spectrum propagation; RW, Richards--Wolf focusing at the objective and final coupling lens; and RW collect, the power-adjoint focus-to-pupil collection map for the backward-traveling field. The complex vector field remains available at every block interface. The focal length of the final coupling lens $L_4$ is configuration dependent ($\SI{25}{\milli\metre}$ for the SMF model and $\SI{200}{\milli\metre}$ for the MMF sweep). Distances and optical element sizes are not to scale.}
  \label{fig:model-schematic}
\end{figure}

To reproduce the camera-plane cloverleaf background and determine how much of it reaches the fiber, our simulation tracks the excitation laser field through the complete optical round trip. The monochromatic electric field is represented by the complex phasor $\mathbf{E}(x,y,z)$ with time dependence $\mathrm{e}^{-\mathrm{i}\omega t}$, where $\omega$ is the angular frequency, $t$ is time, and $\mathrm{i}$ is the imaginary unit. The architecture of the simulation is summarized in \cref{fig:model-schematic}. Only the two-lens excitation telescope is treated paraxially, using a computationally efficient ABCD model to determine the Gaussian-beam radius and wavefront curvature at the beginning of the round trip. Accordingly, only the transverse field components $E_x$ and $E_y$ are retained in this step. Subsequent VASM propagation and the high-NA objective retain the full vector field, including $E_z$, Fresnel reflection is applied plane wave by plane wave, and the returned field is carried through the polarization optics to the selected camera or fiber detector. Superscripts $(+)$ and $(-)$ denote propagation predominantly toward $+z$ and $-z$, respectively.

After the paraxial telescope calculation, propagation between parallel planes is evaluated in the transverse spatial-frequency domain. For forward propagation from $z$ to $z+\ell$ over a distance $\ell>0$,
\begin{align}
  \mathbf{E}(x,y,z+\ell)
  &=\mathcal{F}^{-1}\!\left\{
  \left(\mathbf{I}_3-\frac{\mathbf{k}\mathbf{k}^{\mathsf T}}{k^2}\right)
  \widetilde{\mathbf{E}}(k_x,k_y;z)\mathrm{e}^{\mathrm{i} k_z\ell}\right\},\nonumber\\
  k_z&=\sqrt{k^2-k_x^2-k_y^2}.
  \label{eq:vasm-main}
\end{align}
Here $\widetilde{\mathbf{E}}=\mathcal{F}\{\mathbf{E}\}$, $\mathcal{F}$ is the two-dimensional Fourier transform and $\mathcal{F}^{-1}$ its inverse, $\mathbf{I}_3$ is the $3\times3$ identity matrix, $k$ is the wavenumber in the current propagation medium, and $\mathbf{k}=(k_x,k_y,k_z)^{\mathsf T}$, with transverse components $k_x,k_y$ and longitudinal component $k_z$. Here $\operatorname{Re}$ and $\operatorname{Im}$ denote real and imaginary parts. The branch is chosen such that $\operatorname{Re} k_z\ge0$ and $\operatorname{Im} k_z\ge0$. For sampled arrays, $\mathcal{F}$ and $\mathcal{F}^{-1}$ denote the centered FFT pair. The transverse projector enforces $\mathbf{k}^{\mathsf T}\widetilde{\mathbf{E}}=0$ for each plane-wave component \cite{SongHeYuan2025}.

The objective maps the two transverse pupil-field components to the three-component spatial field $\mathbf{E}_{\mathrm{foc}}^{(+)}$ in the focal region. In its discrete form, the Richards--Wolf map is evaluated using the centered inverse FFT $\mathcal{F}^{-1}$:
\begin{align}
  \mathbf{E}_{\mathrm{foc}}^{(+)}(x,y,z)
  &=\mathcal{F}^{-1}\!\left\{
  C^{(+)}(k_x,k_y;z)\,
  \widetilde{\mathbf{E}}_{\mathrm{RW}}^{(+)}(k_x,k_y)\right\},\nonumber\\
  \widetilde{\mathbf{E}}_{\mathrm{RW}}^{(+)}
  &\equiv \mathbf{M}_{\mathrm{RW}}^{(+)}(k_x,k_y)
  \begin{bmatrix}\Theta E_x^{\mathrm{pup}}\\[0.15ex]\Theta E_y^{\mathrm{pup}}\end{bmatrix}.
  \label{eq:rw-forward-main}
\end{align}
Here $E_x^{\mathrm{pup}}$ and $E_y^{\mathrm{pup}}$ are the transverse field components in the auxiliary Debye pupil after the radial mapping and nominal lens phase, and the aperture function $\Theta$ restricts the admitted pupil field. As described in the Supplementary Information, the forward Richards--Wolf matrix $\mathbf{M}_{\mathrm{RW}}^{(+)}$ contains the aplanatic apodization and vectorial polarization rotation, and $C^{(+)}$ contains the remaining Debye prefactor, axial phase, coordinate Jacobian, global phase convention, and discrete FFT normalization \cite{RichardsWolf1959,Leutenegger2006,HerreraQuintoSu2022}. The pupil and focal planes remain Cartesian arrays, with their sampling related explicitly by the Abbe sine mapping and the FFT. Our Python implementation combines multithreaded FFTs with Numba just-in-time-compiled, parallel kernels. Independent telescope-detuning values can additionally be distributed across worker processes.

At the glass interface, we denote the incident focused angular spectrum by $\widetilde{\mathbf{E}}_{\mathrm{foc}}^{(+)}$. Each plane-wave component is then transformed according to
\begin{equation}
  \widetilde{\mathbf{E}}_{\mathrm r}^{(-)}
  =r_s\big(\hat{\mathbf{s}}^{\mathsf T}\widetilde{\mathbf{E}}_{\mathrm{foc}}^{(+)}\big)\hat{\mathbf{s}}
  +r_p\big((\hat{\mathbf{p}}^{+})^{\mathsf T}\widetilde{\mathbf{E}}_{\mathrm{foc}}^{(+)}\big)\hat{\mathbf{p}}^{-},
  \label{eq:fresnel-main}
\end{equation}
with the local bases of \cref{eq:local-sp-basis}.

Let $z=0$ denote the paraxial focal plane and let the planar sample interface lie at $z=z_{\mathrm{s}}$. With the $\mathrm{e}^{-\mathrm{i}\omega t}$ convention, forward propagation to the interface and backward propagation to an observation plane $z$ give
\begin{equation}
  \widetilde{\mathbf{E}}_{\mathrm r}^{(-)}(k_x,k_y;z)
  =
  \mathrm{e}^{-\mathrm{i} k_z(z-2z_{\mathrm{s}})}
  \mathcal{S}\!\left[
  \widetilde{\mathbf{E}}_{\mathrm{foc},0}^{(+)}(k_x,k_y)
  \right],
  \label{eq:displaced-interface-phase}
\end{equation}
where $\mathcal{S}$ is the local Fresnel map in \cref{eq:fresnel-main} and $\widetilde{\mathbf{E}}_{\mathrm{foc},0}^{(+)}$ is referenced to $z=0$. Thus the displaced interface contributes the angular round-trip factor $\mathrm{e}^{2\mathrm{i} k_z z_{\mathrm{s}}}$ at the paraxial focal plane; translating the planar interface changes this phase but not the local Fresnel coefficients.

The reflected field is collected into the return pupil using the Hilbert-space adjoint of the backward Richards--Wolf pupil-to-focus map, with the adjoint defined by optical-power inner products. The lossless aplanatic Richards--Wolf pupil-to-focus map is an isometry from the admitted pupil space onto the physically reachable focal-field subspace, so its adjoint is the inverse on that subspace and returns the pupil representation of the objective-collectable component of a general transverse propagating focal field. Numerically, collection removes the matched scalar Debye factor and applies the pointwise Moore--Penrose pseudoinverse of the backward $3\times2$ Richards--Wolf matrix. Before each high-NA objective call, the apparatus field on the physical relay-side objective plane, with clear-aperture diameter \SI{5.00}{\milli\metre}, is mapped to the auxiliary Debye pupil using the traced radial geometry, its power-conserving amplitude Jacobian, and the nominal lens phase. After backward Debye collection, the returned field is mapped to the physical relay coordinate, accumulating the lens phase a second time. This fixed prescription-derived model is used in both the calibrated camera calculation and the detuning sweep and is not an image-fit parameter. The operator factorization, coordinate maps, inner products, and numerical tests are given in the Supplementary Information.

In the reported simulations, the crossed PBS/analyzer is represented by a finite-extinction Jones matrix acting on the transverse components $E_x$ and $E_y$. The experimentally adjusted QWP and Glan--Taylor settings are absorbed into the chosen input and analyzer bases and are not independently parameterized. At the fiber facet, the field is weakly converging and nearly transverse. We denote this detector or fiber-facet plane by the subscript $\mathrm{det}$. In the weak-guidance approximation, the crossed-channel SMF metric $\eta_{\mathrm{SMF}}^{(y)}$ is the normalized overlap of the transmitted $y$-polarized field $E_{\mathrm{det},y}$ with a scalar Gaussian fundamental mode $u_0$,
\begin{equation}
  \eta_{\mathrm{SMF}}^{(y)}=
  \frac{\left|\iint u_0^{*}(x,y)E_{\mathrm{det},y}(x,y)\,\mathrm{d} x\,\mathrm{d} y\right|^2}
  {\left(\iint |u_0|^2\,\mathrm{d} x\,\mathrm{d} y\right)
   \left(\iint |E_{\mathrm{det},y}|^2\,\mathrm{d} x\,\mathrm{d} y\right)}.
  \label{eq:smf-overlap-main}
\end{equation}
Thus $\eta_{\mathrm{SMF}}^{(y)}$ is a dimensionless normalized coupling metric for the crossed-channel field.
For the MMF sweep, the model does not resolve individual guided modes. It evaluates the encircled electric-field metric
\begin{align}
  Q_{\mathrm{MMF}}^{(E)}
  &=\frac{1}{2Z_{\mathrm{det}}}
  \iint_{x^2+y^2\le a^2}\! \mathcal{E}^2(x,y)\,\mathrm{d} x\,\mathrm{d} y,\nonumber\\
  \mathcal{E}^2&\equiv |E_{\mathrm{det},x}|^2+|E_{\mathrm{det},y}|^2+|E_{\mathrm{det},z}|^2.
  \label{eq:mmf-power-main}
\end{align}
Here $Q_{\mathrm{MMF}}^{(E)}$ is the finite-core electric-field metric, $a$ is the MMF core radius, $Z_{\mathrm{det}}$ is the wave impedance in the fiber-facet medium, and $E_{\mathrm{det},j}$, $j\in\{x,y,z\}$, are the field components at the detector or fiber-facet plane. At this weakly converging plane, $Q_{\mathrm{MMF}}^{(E)}$ is a paraxial proxy for axial power intercepted by the core. It additionally assumes that the intercepted angular spectrum lies within the MMF acceptance NA. The distinction between \cref{eq:smf-overlap-main,eq:mmf-power-main} is essential: an ideal SMF rejects the cloverleaf background by complex modal orthogonality, whereas the MMF metric adds the intensity-like contributions within a finite core and therefore does not enforce phase cancellation. With the complete generation-and-detection chain established, we can now use it to determine how the excitation-pupil geometry changes both the generated background and the fraction admitted by the detector.

\section{Geometric suppression by controlled pupil underfilling}
\label{sec:geometric-suppression}

The telescope detuning introduced in \cref{eq:delta-d-definition} provides the required control of the excitation pupil. For equal telescope focal lengths $f_{\mathrm{tel}}=f_1=f_2$, a thin-lens estimate places the output focus a distance
\begin{equation}
  s_2=\frac{f_{\mathrm{tel}}(f_{\mathrm{tel}}+\Delta d)}{\Delta d}
  \label{eq:telescope-focus}
\end{equation}
after the second lens for $\Delta d>0$. Propagation from the telescope to the objective then determines the illuminated pupil radius and hence the effective excitation NA.

In the implementation, the ABCD output field is specified in the plane one focal length $f_{\mathrm{tel}}$ after $L_2$, and the subsequent modeled distance to the objective is $L=\SI{1.28}{\metre}$ (set by the mechanical layout of the cryostat-compatible microscope). The telescope focus approaches the objective when $s_2-f_{\mathrm{tel}}\simeq L$, which gives
\begin{equation}
  \Delta d\simeq\frac{f_{\mathrm{tel}}^2}{L}
  =\SI{0.504}{\milli\metre}.
  \label{eq:telescope-geometric-optimum}
\end{equation}
This estimate sets the scale of the broad positive-detuning suppression.

For each $\Delta d$, the model evaluates a local-excitation proxy at the sample plane before reflection,
\begin{align}
  P_{\mathrm{sig}}(\Delta d)
  &=\iint_{x^2+y^2\le r_{\mathrm{sig}}^2}
  S_z^{(+)}(x,y;\Delta d)\,\mathrm{d} x\,\mathrm{d} y,\nonumber\\
  r_{\mathrm{sig}}&=\SI{100}{\nano\metre}.
  \label{eq:signal-proxy}
\end{align}
Here $S_z^{(+)}=\tfrac12\operatorname{Re}[(\mathbf{E}^{(+)}\times\mathbf{H}^{(+)*})\cdot\hat{\mathbf{z}}]$ is the forward axial component of the time-averaged Poynting vector at the sample plane, and $\mathbf{H}^{(+)}$ is the magnetic phasor associated with the forward electric field. The detuning sweep fixes the sample position at the maximum of this excitation proxy for $\Delta d=0$ and holds it fixed at all detunings and proxy radii. The model also evaluates the round-trip background metric $P_{\mathrm{bg}}(\Delta d)\equiv Q_{\mathrm{MMF}}^{(E)}(\Delta d)$ from \cref{eq:mmf-power-main}, evaluated after polarization filtering and refocusing onto the fiber facet, including the co-polarized leakage allowed by the finite analyzer extinction. Because both plotted curves are normalized to the collimated setting, we define the dimensionless background-per-excitation metric

\begin{equation}
  \mathcal{J}(\Delta d)=
  \frac{P_{\mathrm{bg}}(\Delta d)/P_{\mathrm{bg}}(0)}
  {P_{\mathrm{sig}}(\Delta d)/P_{\mathrm{sig}}(0)}.
  \label{eq:figure-of-merit}
\end{equation}
Smaller $\mathcal{J}$ means less accepted laser background per retained local-excitation proxy relative to $\Delta d=0$. The reported curve uses $r_{\mathrm{sig}}=\SI{100}{\nano\metre}$. This radius defines a model-dependent local-excitation proxy rather than an electrodynamic AuNR signal. A targeted sensitivity calculation for $r_{\mathrm{sig}}=$\SIlist{50;100;200;300}{\nano\metre} leaves the fitted minimum position nearly unchanged at fixed sampling; details and numerical limitations are given in the Supplementary Information.

\begin{figure}[t]
  \centering
    \includegraphics[width=\textwidth]{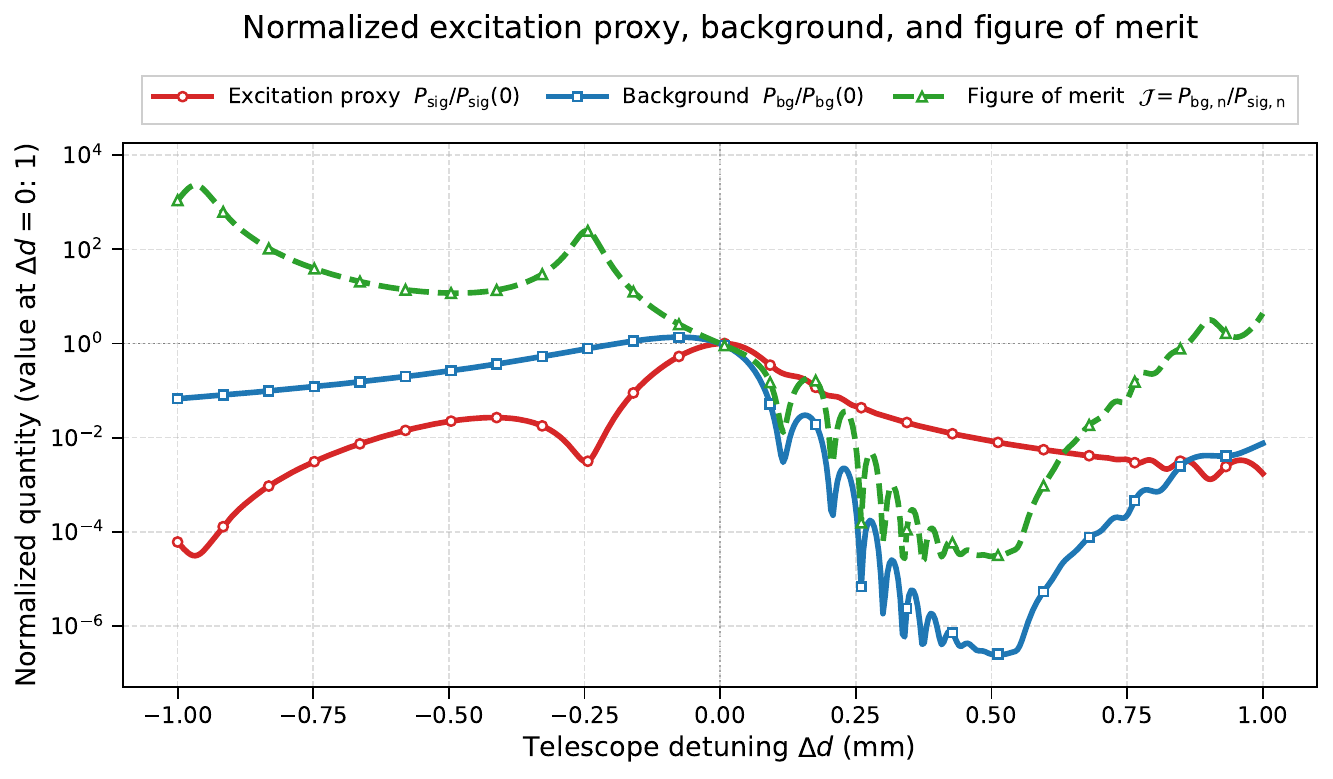}
  \caption{Predicted geometric suppression versus telescope detuning. Near the suppression minimum, positive detuning underfills the objective and reduces the accepted cloverleaf background substantially more strongly than the local-excitation proxy. The local-excitation proxy, finite-core background metric, and their ratio $\mathcal{J}$ are normalized to a separately calculated $\Delta d=0$ reference. The plotted curve uses a $4096^2$ grid; the dashed green curve shows $\mathcal{J}$.}
  \label{fig:simulation-sweep}
\end{figure}

The response is strongly asymmetric, as shown in \cref{fig:simulation-sweep}. For $\Delta d<0$, the pupil remains filled or overfilled and the high-angle spectrum continues to generate a strong cloverleaf background. For $\Delta d>0$, underfilling reduces the effective excitation NA and directly suppresses the high-angle plane-wave components responsible for \cref{eq:cross-polarized-angular-component}. The residual field is also redistributed at the detector such that a smaller fraction falls within the MMF core. The mechanism therefore has two contributions: less cross-polarized field is generated, and less of the residual field is accepted. Although \cref{eq:telescope-focus} is only a geometric estimate, it explains the broad suppression near \SI{0.5}{\milli\metre}. Diffraction at the excitation-path cleanup aperture produces fine superimposed oscillations in the finite-core background near this broad suppression through coherent interference, giving the complete metric deeper, narrow minima at smaller positive detunings (see Supplementary Information). In the linear regime, the reduced local-excitation proxy can be compensated by increasing the incident power; at the restored reference excitation, the accepted background relative to its collimated-reference value is $\mathcal{J}$ and is therefore much lower near the suppression minimum.

Pupil underfilling also reduces the weight of the outer objective region, where beam decentering, objective tilt, coma, and other residual aberrations have their largest influence. Reducing the effective excitation NA would by itself broaden an ideal diffraction-limited excitation focus; the detected resolution, however, is not set by the excitation focus alone. Because the fiber facet is conjugate to the sample focal plane, fiber coupling provides detection-side spatial filtering, meaning the recorded point-spread function is governed by the excitation distribution together with the detection acceptance. Thus part of the transverse localization is retained by the fiber-coupling geometry, while underfilling reduces the weight of outer rays that generate background and are sensitive to aberrations. This trade-off makes the realized point-spread function more symmetric and more clearly distinguishable from the background. The same reduction of high-angle content also improves the signal to background ratio when an SMF is used: imperfections in phase or intensity distribution can lead to coupling of background light in the SMF, but now their overlap with the fiber modes is geometrically reduced yielding a much more robust system. In the following, we use MMF detection  to quantify suppression of the background itself without relying on ideal single-mode cancellation.

\section{MMF experiment}
\label{sec:experiment}

\begin{figure}[t]
  \centering
  \begin{subfigure}[b]{0.49\textwidth}
    \centering
    \includegraphics[width=\linewidth]{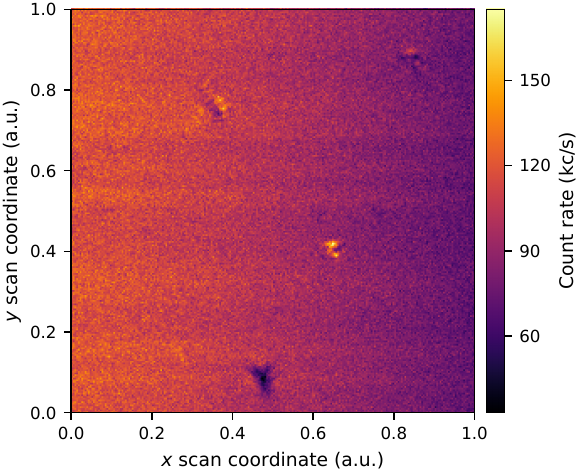}
    \caption{$\Delta d=\SI{0}{\milli\metre}$}
    \label{fig:mmf-collimated}
  \end{subfigure}\hfill
  \begin{subfigure}[b]{0.49\textwidth}
    \centering
    \includegraphics[width=\linewidth]{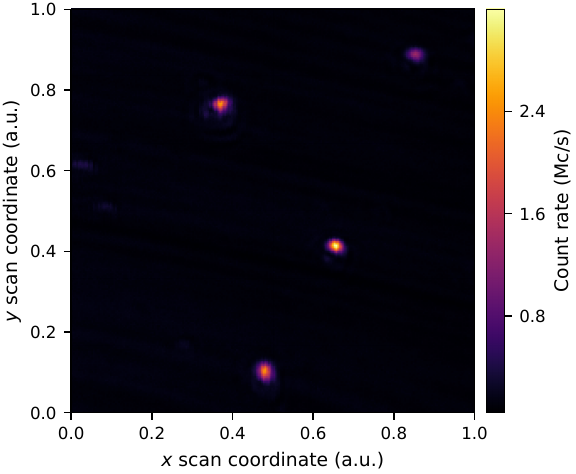}
    \caption{$\Delta d=\SI{0.42}{\milli\metre}$}
    \label{fig:mmf-underfilled}
  \end{subfigure}
  \caption{Representative MMF-detected scans of the AuNR sample. The scan coordinates are shown in arbitrary units because no translation-stage calibration was performed; the color bars give the detected count rate, with an independent color scale for each panel. (a) Collimated reference setting, $\Delta d=\SI{0}{\milli\metre}$. (b) Positive telescope detuning, $\Delta d=\SI{0.42}{\milli\metre}$. At positive detuning the AuNR features are more symmetric and visually point-like, consistent with a reduced coherent background and weaker outer-pupil aberrations.}
  \label{fig:mmf-scans}
\end{figure}

To test whether pupil underfilling reduces the cross-polarized background itself, rather than merely improving or worsening the symmetry cancellation of a centered SMF, we use an MMF as detection fiber. The MMF admits the higher-order cloverleaf background, so changes in the measured background probe its generation and finite-core acceptance without relying on ideal single-mode orthogonality. In the collimated setting $\Delta d=0$, the admitted coherent background interferes with the AuNR scattering and residual aberrations distort the observed feature. The more symmetric features at positive detuning are consistent with reduced coherent background and weaker weighting of the aberration-sensitive outer pupil, as shown in \cref{fig:mmf-scans}.

We swept $\Delta d$ in steps of $\SI{0.02}{\milli\metre}$ while tracking the local background and one representative AuNR feature. The incident laser power was deliberately adjusted during the sweep to compensate the decreasing excitation efficiency.

\begin{figure}[t]
  \centering
  \begin{subfigure}[b]{0.49\textwidth}
    \centering
    \includegraphics[width=\linewidth]{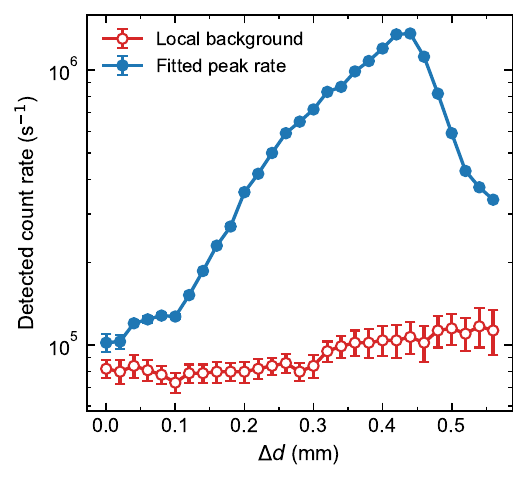}
    \caption{Fitted peak rate and local background}
    \label{fig:experimental-counts}
  \end{subfigure}\hfill
  \begin{subfigure}[b]{0.49\textwidth}
    \centering
    \includegraphics[width=\linewidth]{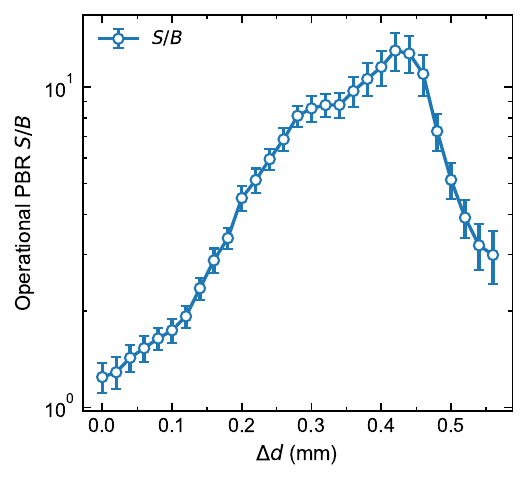}
    \caption{Operational peak-to-background ratio}
    \label{fig:experimental-pbr}
  \end{subfigure}
  \caption{Experimental MMF telescope-detuning sweep. (a) Total fitted peak count rate $S$ and independently estimated local-background count rate $B$ as functions of telescope detuning $\Delta d$. (b) Corresponding operational ratio $\mathrm{PBR}_{\mathrm{op}}=S/B$. The highest operational ratio in the present alignment occurs for positive detuning in the range $\Delta d=$\SIrange{0.40}{0.45}{\milli\metre} and is approximately one order of magnitude larger than at the collimated reference setting.}
  \label{fig:experimental-sweep}
\end{figure}

At each setting, the total feature-peak rate $S$ was obtained from a local two-dimensional Gaussian fit, while the local background rate $B$ was estimated separately from a nearby local-background region. We define the operational peak-to-background ratio (PBR)
\begin{equation}
  \mathrm{PBR}_{\mathrm{op}}=\frac{S}{B}.
  \label{eq:operational-pbr}
\end{equation}
For $\Delta d$ values close to zero, the detected feature contains coherent interference between the AuNR-scattered field and the residual laser field; consequently, the difference $S-B$ is not the isolated scattered power of the AuNR. \Cref{fig:experimental-sweep} shows the result of the experimental telescope-detuning sweep.

The operational ratio $\mathrm{PBR}_{\mathrm{op}}$ has a one-sided maximum in the range \SIrange{0.40}{0.45}{\milli\metre}, in qualitative agreement with the broad positive-detuning suppression in the simulation. The agreement is in sign and scale; the present data do not resolve the individual simulated oscillations or determine which combination of experimental telescope tilt, beam centering, aberrations, sample position, and detector alignment accounts for the remaining shift. In the present alignment, $\mathrm{PBR}_{\mathrm{op}}$ increases from $1.24$ at the collimated reference to $13.0$ at $\Delta d=\SI{0.42}{\milli\metre}$, a factor of $10.4$. At the same positive-detuning optimum identified by the MMF sweep, an auxiliary SMF measurement, after reoptimizing the fiber coupling and QWP, improved the attainable laser suppression from about $5.5$ to at least $7.5$ orders of magnitude relative to the incident laser.

\section{Discussion and conclusion}
\label{sec:discussion}

The combined model and measurements identify controlled pupil underfilling as a practical way to suppress intrinsic cross-polarized background in a high-NA resonant dark-field microscope. The method acts before the crossed detection polarizer by reducing the high-angle plane-wave components that generate the cloverleaf background, and it additionally lowers the fraction of residual background accepted by a finite detector.

The phase-resolved description also clarifies the roles of SMF and MMF detection. In an ideal centered system, the sign-alternating quadrupolar phase shown in \cref{fig:cloverleaf-phase} cancels in the overlap with the even SMF fundamental mode. Real microscopes do not maintain this symmetry perfectly, especially after small alignment changes. Underfilling reduces both the field that must be canceled and its sensitivity to outer-pupil aberrations, consistent with the auxiliary SMF result at the optimum identified by the MMF sweep. The MMF experiment measures the end-to-end PBR without the ideal complex-field cancellation of a centered SMF.

Our approach is complementary to modal extinction induced by reflection in confocal microscopes \cite{Benelajla2021,Steindl2023}. Those studies exploit a reflection-generated higher-order mode together with SMF filtering. Here the limiting field is generated by the combination of high-NA focusing and sample-interface reflection, and the mitigation is to reduce its generation and finite-core acceptance. Both mechanisms can coexist in a practical microscope and could be optimized jointly.

The model used does not take into account alignment errors inside the microscope system, manufacturing errors, objective misalignment, or coating-dependent polarization changes. 
Within those bounds, the Cartesian end-to-end model provides more than a prediction of the final camera image. Because the complex vector field is retained through the experimentally relevant planes, the framework can identify where background is generated, where it is redistributed, and how it overlaps or falls within the chosen fiber model. Therefore, it supplies a quantitative basis for alignment diagnostics, tolerance studies, and future optimization of (cryogenic) resonant microscopes. The measured positive-detuning optimum and order-of-magnitude increase in $\mathrm{PBR}_{\mathrm{op}}$ support geometric laser suppression as a simple and useful control parameter for robust high-NA dark-field operation.
Replacing the one-to-one telescope used for defocusing with other ways to shape the excitation beam phase using more complex patterns might further improve the background light suppression.

\begin{backmatter}
\bmsection{Funding}
This research was funded by the Austrian Science Fund (FWF) [10.55776/COE1] and [10.55776/I6923]. For open access purposes, the author has applied a CC BY public copyright license to any author-accepted manuscript version arising from this submission.

\bmsection{Acknowledgments}
We thank Monalisa Garai (Institute of Applied Physics, Johannes Kepler University Linz) for providing the gold nanorods.

\bmsection{Disclosures}
The authors declare no conflicts of interest.

\bmsection{Data availability}
Data underlying the results presented in this paper are not publicly available at this time but may be obtained from the authors upon reasonable request.
The controlled-defocusing concept was previously presented at the 2025 Joint Annual Meeting of the Austrian and Swiss Physical Societies, and the broader apparatus, model, and suppression study were documented in a master's thesis \cite{MaierKernbachSchell2025,MaierThesis2025}.

\bmsection{Supplemental document}
See Supplement 1 for supporting content.
\end{backmatter}

\end{document}


\maketitle
\renewcommand{\thesection}{S\arabic{section}}
\renewcommand{\thesubsection}{\thesection.\arabic{subsection}}

\tableofcontents
\clearpage

\section{Conventions, coordinates, and notation}
\label{sec:sup-conventions}

This supplement provides the derivations, conventions for the Python implementation, and numerical checks supporting the end-to-end vectorial model presented in the main text. After specifying model parameters in \cref{sec:sup-parameters}, we follow the field through propagation, focusing, reflection, collection, and detection with a single-mode fiber (SMF) or multimode fiber (MMF) in \cref{sec:sup-vasm,sec:sup-rw-forward,sec:sup-fresnel,sec:sup-inverse,sec:sup-detection}. \cref{sec:sup-telescope} then relates telescope detuning to the suppression mechanism, and \cref{sec:sup-comparisons,sec:sup-verification} describe the experimental comparisons and numerical checks.

Conventions shared by the complete optical path are fixed here. The optical axis is the laboratory $z$ axis. The incident field travels predominantly in the $+z$ direction toward the sample and the reflected field travels predominantly in the $-z$ direction. The excitation polarization is prepared along $\hat{\mathbf{x}}$ and the crossed detection channel transmits $\hat{\mathbf{y}}$. Monochromatic fields are represented by complex phasors with real-valued time-dependent electric field
\begin{equation}
  \mathbf{E}_{\mathrm{real}}(\mathbf{r},t)=\operatorname{Re}\!\left[\mathbf{E}(\mathbf{r})\mathrm{e}^{-\mathrm{i}\omega t}\right].
  \label{eq:sup-phasor}
\end{equation}
Here $\mathbf{r}=(x,y,z)^{\mathsf T}$ is position, $t$ is time, $\omega$ is the angular frequency, $\mathbf{E}$ is the electric phasor, and $\mathrm{i}$ is the imaginary unit; $\operatorname{Re}$ and $\operatorname{Im}$ denote real and imaginary parts. The hatted Cartesian vectors are unit vectors along the corresponding axes. Superscripts $(+)$ and $(-)$ denote propagation predominantly along $+z$ and $-z$, respectively. An asterisk denotes componentwise complex conjugation, and $\mathsf T$ denotes transpose. Fourier-space quantities and collection operators are defined where they enter the propagation and collection calculations.

The paraxial focal plane of the objective defines $z=0$, and the planar sample interface is located at $z=z_{\mathrm{s}}$.

\section{Experimental and numerical parameters}
\label{sec:sup-parameters}

\Cref{tab:sup-parameters} collects the parameters for the optical path shown in main-text Figs.~1 and~5. The relay distances are listed in propagation order. Derived objective quantities are introduced with the pupil mapping in \cref{sec:sup-rw-forward}; the experimental analysis procedures are given in \cref{sec:sup-comparisons}.

\begin{table}[H]
\centering
\caption{Parameters used in the manuscript calculations, with rounded objective values. Here $D$ is the telescope lens separation, $a$ is the MMF core radius, MFD denotes mode-field diameter, and PBS denotes polarizing beam splitter. Fiber and analyzer inputs are used as specified in \cref{sec:sup-detection}.}
\label{tab:sup-parameters}
\begin{tabularx}{\textwidth}{@{}>{\raggedright\arraybackslash}p{0.27\textwidth}>{\centering\arraybackslash}p{0.28\textwidth}>{\raggedright\arraybackslash}X@{}}
\toprule
Quantity & Symbol & Value or definition \\
\midrule
Vacuum wavelength & $\lambda_0$ & $\SI{785}{\nano\metre}$ \\
Objective numerical aperture & $\mathrm{NA}$ & $0.68$ \\
Debye focal-length parameter & $f$ & $\SI{3.1}{\milli\metre}$ (coordinate scale) \\
Objective part & --- & Thorlabs 354330-B \\
Relay-side clear-aperture diameter & $D_{\mathrm{phys}}$ & $\SI{5.00}{\milli\metre}$ \\
Incident/focal-medium index & $n_1$ & $1.0$ \\
Glass refractive index & $n_2$ & $1.53$ (model input) \\
Telescope focal lengths & $f_1,f_2$ & $\SI{25.4}{\milli\metre}$ each \\
Telescope detuning & $\Delta d$ & $D-(f_1+f_2)$ \\
Input Gaussian field radius & $w_0$ & $\SI{2.8}{\milli\metre}$ ($1/e$ field) \\
Forward relay distances & --- & $\SI{0.10}{\metre}$, $\SI{1.18}{\metre}$ \\
Return relay distances & --- & $\SI{1.18}{\metre}$, $\SI{0.04}{\metre}$, $\SI{0.35}{\metre}$ \\
Cleanup/detection aperture diameters & --- & $\SI{10}{\milli\metre}$ each \\
MMF core diameter & $2a$ & $\SI{62.5\pm2.5}{\micro\metre}$ nominal \\
SMF model MFD & --- & $\SI{4.73}{\micro\metre}$ \\
SMF coupling-lens focal length & --- & $\SI{25}{\milli\metre}$ \\
MMF coupling-lens focal length & --- & $\SI{200}{\milli\metre}$ \\
Local-excitation-proxy radius & $r_{\mathrm{sig}}$ & $\SI{100}{\nano\metre}$ \\
Final detuning-sweep grid & $N_x=N_y$ & $4096$ \\
Pupil computational width & $L_x=L_y$ & $\SI{70}{\milli\metre}$ \\
Modeled PBS intensity extinction & $\Gamma_{\mathrm{PBS}}$ & $10^8$ \\
\bottomrule
\end{tabularx}
\end{table}

\section{Full-vector angular-spectrum propagation}
\label{sec:sup-vasm}

The propagation stages in main-text Sec.~4 propagate the complex field from the telescope to the objective and, after reflection at the sample interface and collection with the same objective, through the return relay. The model uses different propagation descriptions where their assumptions and numerical advantages are appropriate. The paraxial two-lens excitation telescope is evaluated with Gaussian-beam ABCD propagation for the input field radius $w_0$ in \cref{tab:sup-parameters}. The initial telescope field is therefore represented by its two transverse components $E_x$ and $E_y$, with the small paraxial $E_z$ component neglected. Propagation between subsequent parallel planes then uses the full-vector angular-spectrum method (VASM) described in this section \cite{SongHeYuan2025}, while the high-NA objective is handled by the Richards--Wolf map derived in \cref{sec:sup-rw-forward}.

Before diving into our VASM model, we fix some definitions. The vacuum wavelength is $\lambda_0$, the vacuum wavenumber is $k_0=2\pi/\lambda_0$, and the wavenumber in a lossless medium of refractive index $n$ is $k=nk_0$. Tildes denote transverse Fourier transforms. At a fixed axial plane, $\mathcal{F}$ and $\mathcal{F}^{-1}$ denote the two-dimensional Fourier transform and its inverse, with transverse wavevector components $k_x,k_y$. We use the continuous transform pair over the real plane $\mathbb{R}^2$
\begin{align}
  \widetilde{\mathbf{E}}(k_x,k_y)
  &=\iint_{\mathbb{R}^2}\mathbf{E}(x,y)
  \mathrm{e}^{-\mathrm{i}(k_xx+k_yy)}\,\mathrm{d} x\,\mathrm{d} y,
  \label{eq:sup-ft}\\
  \mathbf{E}(x,y)
  &=\frac{1}{(2\pi)^2}\iint_{\mathbb{R}^2}\widetilde{\mathbf{E}}(k_x,k_y)
  \mathrm{e}^{\mathrm{i}(k_xx+k_yy)}\,\mathrm{d} k_x\,\mathrm{d} k_y.
  \label{eq:sup-ift}
\end{align}
In discrete formulas, $\mathcal{F}$ and $\mathcal{F}^{-1}$ denote the corresponding centered two-dimensional fast Fourier transform (FFT) and inverse FFT. Let $k_t^2=k_x^2+k_y^2$. The longitudinal wavenumber is
\begin{equation}
  k_z=\sqrt{k^2-k_t^2},
  \qquad \operatorname{Re} k_z\ge0,\quad \operatorname{Im} k_z\ge0,
  \label{eq:sup-kz}
\end{equation}
so propagating plane-wave components have $k_z\ge0$ and evanescent plane-wave components decay for forward propagation. The propagating components can be pictured as plane waves traveling at different angles, whose evolving relative phases determine their interference in the next plane. VASM computes this coherent superposition, including any evanescent decay, while ensuring that the electric-field components satisfy Maxwell's equations for each wavevector. We will now formulate these steps explicitly, starting with the electromagnetic constraint on each plane-wave component.

In a homogeneous isotropic medium, let $\mathbf{k}=(k_x,k_y,k_z)^{\mathsf T}$ denote the wavevector of a forward plane-wave component; its longitudinal sign is reversed for backward propagation. Each plane-wave component satisfies Maxwell transversality,
\begin{equation}
  \mathbf{k}^{\mathsf T}\widetilde{\mathbf{E}}=0.
  \label{eq:sup-transversality}
\end{equation}
For an arbitrary sampled three-component spectrum, its transverse part is obtained with
\begin{equation}
  \mathbf{P}(\mathbf{k})=\mathbf{I}_3-\frac{\mathbf{k}\mathbf{k}^{\mathsf T}}{k^2}.
  \label{eq:sup-projector}
\end{equation}
Here $\mathbf{I}_3$ is the $3\times3$ identity matrix. By \cref{eq:sup-kz}, $\mathbf{k}^{\mathsf T}\mathbf{k}=k_t^2+k_z^2=k^2$,
so $\mathbf{P}^2=\mathbf{P}$ and $\mathbf{k}^{\mathsf T}\mathbf{P}=0$
for both propagating and evanescent components.

With this we can calculate the forward propagation from $z$ to $z+\ell$ over a distance $\ell>0$ as
\begin{equation}
  \mathbf{E}(x,y,z+\ell)=\mathcal{F}^{-1}\!\left\{
    \mathbf{P}(\mathbf{k})\widetilde{\mathbf{E}}(k_x,k_y;z)
    \mathrm{e}^{\mathrm{i} k_z\ell}
  \right\}.
  \label{eq:sup-vasm}
\end{equation}
The same VASM propagation rule is used along the return relay, with the downstream coordinate specified in \cref{sec:sup-detection}. For $k_t>k$, $k_z=\mathrm{i}\alpha$ with $\alpha>0$, so the transfer factor is $\mathrm{e}^{-\alpha\ell}$. The objective-admitted spectrum in the present model is propagating because $\mathrm{NA}<n_1$, while the generic VASM implementation retains the same branch logic for arbitrary sampled fields \cite{HerreraQuintoSu2022}.

The local-excitation and power-conservation calculations also require the magnetic field, so that power is evaluated from the axial Poynting flux. For the $\mathrm{e}^{-\mathrm{i}\omega t}$ convention, the magnetic angular spectrum is
\begin{equation}
  \widetilde{\mathbf{H}}(k_x,k_y)=\frac{1}{kZ}\mathbf{k}\times\widetilde{\mathbf{E}}(k_x,k_y),
  \label{eq:sup-H-from-E}
\end{equation}
where $Z=Z_0/n$ is the wave impedance in a nonmagnetic lossless medium and $Z_0$ is the vacuum wave impedance. The time-averaged axial Poynting flux is
\begin{equation}
  S_z(x,y)=\frac12\operatorname{Re}\!\left[E_xH_y^*-E_yH_x^*\right].
  \label{eq:sup-poynting}
\end{equation}
For a field propagating toward $-z$, the negative longitudinal wavevector is used in \cref{eq:sup-H-from-E}; $S_z$ then has the corresponding negative sign. Detector powers are reported with the propagation-oriented sign, i.e. as positive power flowing toward the detector.

On a grid with pixel pitches $\Delta x$ and $\Delta y$, the implementation applies \cref{eq:sup-projector} pointwise to the FFT arrays, multiplies by the propagation factor, and transforms back. Centering follows the standard \texttt{ifftshift}, \texttt{fft2}, and \texttt{fftshift} convention. The same transform convention is used in every VASM propagation step. A focusing lens could in principle also be represented by a phase mask followed by VASM; at high NA, however, using one Cartesian sampling for a millimetre-scale pupil and a diffraction-limited focal field is prohibitively memory intensive. The FFT-native Richards--Wolf map instead links separately sampled pupil and focal grids through auxiliary sine-pupil coordinates, which motivates the next section.

\section{Forward Richards--Wolf objective map}
\label{sec:sup-rw-forward}

The objective is the stage which converts the relay beam into a high-NA focal field and hence supplies the angular spectrum reflected by the sample. In the Richards--Wolf description, the focal field is a coherent superposition of plane waves. Each pupil position labels a contribution whose nominal propagation direction is set by the lens geometry and whose complex weight is obtained from the local pupil field. The implementation in main-text Sec.~4 separates the prescribed physical lens geometry from the Richards--Wolf focusing calculation. The former maps the physical pupil of the aspheric lens to auxiliary sine-pupil coordinates; the latter rotates the polarization and synthesizes the focal field on its own Cartesian grid.

The relay field is first represented on the physical relay-side objective plane, whose clear-aperture diameter is $D_{\mathrm{phys}}=\SI{5.00}{\milli\metre}$. We trace collimated meridional rays through the two aspheric surfaces of the manufacturer's 354330-B prescription, using its D-ZK3M glass dispersion at \SI{785}{\nano\metre}. The resulting ray angle $\theta(r)$, measured from $+z$, defines a radial map from physical pupil radius $r$ to the auxiliary Debye sine-pupil radius $r_{\mathrm{D}}$. The Debye formulation permits this ray-traced mapping because it does not require the physical pupil to obey the sine condition: a general ray-projection function can be used with its corresponding energy-conserving apodization \cite[Sec.~II]{ZapataRodriguez2007}. Here we implement that scalar mapping and weight before the vector Richards--Wolf pupil-to-focus map:
\begin{equation}
  r_{\mathrm{D}}=h(r)=f\sin\theta(r),\qquad
  J(r)=\frac{h(r)h'(r)}{r},\qquad J(0)=h'(0)^2.
  \label{eq:sup-pupil-rescaling-ratio}
\end{equation}
Here $h'(r)=\mathrm{d}h/\mathrm{d}r$, and $J(r)$ is the transverse-area Jacobian of the radial map. The two-dimensional vectors $\mathbf{r}_{\mathrm{phys}}$ and $\mathbf{r}_{\mathrm{D}}$ locate points in the physical and Debye pupils, with lengths $r$ and $r_{\mathrm{D}}$, respectively. The radial map preserves azimuth within each registered pupil. For a focal transverse wavevector of azimuth $\phi$, the nominal incident and return pupil positions have azimuths $\phi+\pi$ and $\phi$, respectively, in a common laboratory frame. The nominal scalar optical-path difference $W(r)$ is referenced to the paraxial focal plane, with the on-axis value subtracted so that $W(0)=0$; it is calculated from the traced optical path and the outgoing ray's phase at that plane. With $\mathbf{r}_{\mathrm{D}}=h(r)\mathbf{r}_{\mathrm{phys}}/r$ (using $h(r)/r\to h'(0)$ on axis), the incident field supplied to the Richards--Wolf pupil-to-focus map is
\begin{equation}
  \mathbf{E}_{\mathrm{D}}(\mathbf{r}_{\mathrm{D}})
  =\frac{\mathrm{e}^{\mathrm{i}k_0W(r)}}{\sqrt{J(r)}}\,
    \mathbf{E}_{\mathrm{phys}}(\mathbf{r}_{\mathrm{phys}}).
  \label{eq:sup-physical-to-debye}
\end{equation}
The field subscripts $\mathrm{phys}$ and $\mathrm{D}$ denote the physical and auxiliary Debye pupils, respectively. The amplitude Jacobian preserves $\int|\mathbf{E}|^2\,\mathrm{d}^2r$ in the continuous limit. Thus, the complex field at each physical pupil position is transferred to the auxiliary coordinate corresponding to its traced direction; $J^{-1/2}$ compensates for the change of area, while $\mathrm{e}^{\mathrm{i}k_0W}$ supplies the nominal lens phase. The return transformation is introduced with collection in \cref{sec:sup-inverse}. The numerical-aperture window is applied once when forming the admitted input to the Richards--Wolf pupil-to-focus map, with its edge at $h(D_{\mathrm{phys}}/2)$.

We retain $f=\SI{3.1}{\milli\metre}$ as the auxiliary coordinate scale. The composed map has the physical paraxial focal length $f_{\mathrm{par}}=f/h'(0)=\SI{3.09544}{\milli\metre}$ and marginal $\mathrm{NA}=0.680215$ at \SI{785}{\nano\metre}, giving the Debye sine-pupil diameter $D_{\mathrm{D}}=2f\mathrm{NA}/n_1=\SI{4.21734}{\milli\metre}$. The different physical and Debye-pupil diameters describe the same admitted rays in different coordinates. This correspondence translates pupil underfilling on the real aspheric lens into the angular illumination used in the focusing and reflection calculations. The same trace reproduces \SI{3.10000}{\milli\metre} at the \SI{830}{\nano\metre} design wavelength. These prescription-derived quantities and $W$ are fixed in the camera calibration and detuning sweep. This remains a Debye focal-region model with centered nominal geometry and unit polarization-independent lens transmission; manufacturing errors, misalignment, and coating-dependent amplitude or polarization changes are not included.

The Richards--Wolf pupil-to-focus map now converts the two-component auxiliary pupil field into the full three-component high-NA focal field \cite{RichardsWolf1959,Leutenegger2006,HerreraQuintoSu2022}. Let $(x_1,y_1)$ denote these Debye-pupil coordinates and $f$ the auxiliary focal-length parameter. The Cartesian sine-coordinate mapping is
\begin{equation}
  k_x=\frac{k_1}{f}x_1,
  \qquad
  k_y=\frac{k_1}{f}y_1,
  \qquad
  k_1=\frac{2\pi n_1}{\lambda_0}.
  \label{eq:sup-abbe-map}
\end{equation}
For this pupil-to-focus map, $k=k_1$. The nominal Debye-pupil radius is $R=f\mathrm{NA}/n_1$. The smooth numerical-aperture function is $\Theta(x_1,y_1)=\tfrac12\{1+\tanh[2.2(R-\sqrt{x_1^2+y_1^2})/(0.0024R)]\}$, with half amplitude transmission at radius $R$. We denote its retained support in the mapped spectral coordinates by $\Omega_{\Theta}=\{(k_x,k_y):\Theta(x_1,y_1)\ge10^{-12}\}$. Values below this threshold are set exactly to zero in both the pupil-to-focus and collection maps; the discrete operator uses the samples in $\Omega_{\Theta}$.

Power conservation under the aplanatic mapping gives the amplitude factor
\begin{equation}
  A_{\mathrm{ap}}(k_x,k_y)=
  \sqrt{\frac{n_{\mathrm{in}}}{n_1}}\sqrt{\frac{k_z}{k_1}}
  =\sqrt{\frac{n_{\mathrm{in}}}{n_1}}\sqrt{\cos\theta},
  \label{eq:sup-apodization}
\end{equation}
where $n_{\mathrm{in}}$ is the refractive index on the pupil side. For the present objective operated in air, $n_{\mathrm{in}}=n_1=1$.

Let $\phi=\operatorname{atan2}(k_y,k_x)$ be the azimuth measured from $+x$ toward $+y$, with $\sin\theta=k_t/k_1$. In these angular coordinates, the forward Richards--Wolf matrix is
\begin{equation}
\mathbf{M}_{\mathrm{RW}}^{(+)}(\theta,\phi)=A_{\mathrm{ap}}
\begin{bmatrix}
 \sin^2\phi+\cos\theta\cos^2\phi & (\cos\theta-1)\sin\phi\cos\phi\\
 (\cos\theta-1)\sin\phi\cos\phi & \cos^2\phi+\cos\theta\sin^2\phi\\
 -\sin\theta\cos\phi & -\sin\theta\sin\phi
\end{bmatrix}.
\label{eq:sup-rw-matrix-angular}
\end{equation}
Its two columns are the aplanatically weighted plane-wave polarization vectors associated with unit $x$- and $y$-polarized pupil amplitudes. The matrix rotates the pupil polarization into the plane perpendicular to each ray direction. For oblique rays, this generally introduces a longitudinal component $E_z$ in the laboratory frame. At $k_t=0$, the analytic limit is assigned explicitly,
\begin{equation}
  \mathbf{M}_{\mathrm{RW}}^{(+)}(0)=A_{\mathrm{ap}}(0)
  \begin{bmatrix}1&0\\0&1\\0&0\end{bmatrix}.
  \label{eq:sup-rw-axis-limit}
\end{equation}

Write $E_x^{\mathrm{pup}}$ and $E_y^{\mathrm{pup}}$ for the transverse components of $\mathbf{E}_{\mathrm{D}}$ at $\mathbf{r}_{\mathrm{D}}=(x_1,y_1)^{\mathsf T}$, before applying $\Theta$. Their $(k_x,k_y)$ arguments below are obtained by the coordinate substitution in \cref{eq:sup-abbe-map}. With the pupil vector
\begin{equation}
  \mathbf{e}_{\mathrm{pup}}=\begin{bmatrix}\Theta E_x^{\mathrm{pup}}\\ \Theta E_y^{\mathrm{pup}}\end{bmatrix},
  \label{eq:sup-pupil-vector}
\end{equation}
the continuous pupil-to-focus map is
\begin{equation}
  \mathbf{E}_{\mathrm{foc}}^{(+)}(x,y,z)
  =\frac{-\mathrm{i} f\mathrm{e}^{-\mathrm{i} k_1f}}{2\pi}
  \iint_{(k_x,k_y)\in\Omega_{\Theta}}
  \frac{\mathrm{e}^{\mathrm{i}(k_xx+k_yy+k_zz)}}{k_z}
  \mathbf{M}_{\mathrm{RW}}^{(+)}(k_x,k_y)\mathbf{e}_{\mathrm{pup}}(k_x,k_y)
  \,\mathrm{d} k_x\,\mathrm{d} k_y.
  \label{eq:sup-rw-continuous}
\end{equation}
The global phase $\mathrm{e}^{-\mathrm{i} k_1f}$ does not affect an isolated intensity but is retained because the complete model is phase coherent.

For a centered array with $N_x,N_y$ samples and pupil pixel pitches $\Delta x_1,\Delta y_1$, the spectral pitches satisfy $\Delta k_x=(k_1/f)\Delta x_1$ and $\Delta k_y=(k_1/f)\Delta y_1$. Because the numerical inverse FFT includes $(N_xN_y)^{-1}$, the sampled scalar factor is
\begin{equation}
  C^{(+)}(k_x,k_y;z)
  =\frac{-\mathrm{i} f}{2\pi k_z}
   \mathrm{e}^{-\mathrm{i} k_1f}\mathrm{e}^{\mathrm{i} k_zz}
   (\Delta k_x\Delta k_yN_xN_y).
  \label{eq:sup-Cdisc-forward}
\end{equation}
The discrete pupil-to-focus map is therefore
\begin{equation}
  \mathbf{E}_{\mathrm{foc}}^{(+)}
  =\operatorname{IFFT}_2\!\left[
  C^{(+)}\mathbf{M}_{\mathrm{RW}}^{(+)}\mathbf{e}_{\mathrm{pup}}
  \right].
  \label{eq:sup-rw-discrete}
\end{equation}
Here $\operatorname{IFFT}_2$ is the centered two-dimensional inverse FFT. The focal pixel pitches $\Delta x_{\mathrm{foc}},\Delta y_{\mathrm{foc}}$ follow from the FFT relation,
\begin{equation}
  \Delta x_{\mathrm{foc}}=\frac{\lambda_0 f}{n_1L_x},
  \qquad
  \Delta y_{\mathrm{foc}}=\frac{\lambda_0 f}{n_1L_y},
  \label{eq:sup-focal-sampling}
\end{equation}
where $L_x=N_x\Delta x_1$ and $L_y=N_y\Delta y_1$ are the pupil computational widths. Thus the representation remains Cartesian while the physical sampling changes in a controlled, reciprocal way between the pupil and focal planes. This is the practical advantage of FFT-native Debye implementations \cite{Leutenegger2006,HerreraQuintoSu2022}. The resulting focal angular spectrum is the field incident on the glass interface, so the next operation is its pointwise Fresnel reflection.

\section{Fresnel reflection and cloverleaf symmetry}
\label{sec:sup-fresnel}

Reflection converts the focused excitation field into the return field whose crossed component produces the cloverleaf background in main-text Sec.~3. We first specify the reflection and displacement phases, then extract the angular dependence that explains why pupil underfilling suppresses this background.

The forward objective map supplies one incident plane-wave component for every admitted $(k_x,k_y)$. The incident and reflected wavevectors are
\begin{equation}
  \mathbf{k}^{+}=(k_x,k_y,k_z)^{\mathsf T},
  \qquad
  \mathbf{k}^{-}=(k_x,k_y,-k_z)^{\mathsf T}.
  \label{eq:sup-kpm}
\end{equation}
The angles $\theta,\phi$ are those defined in \cref{sec:sup-rw-forward}. To reflect each component in its own plane of incidence, define
\begin{align}
  \hat{\mathbf{s}}&=(-\sin\phi,\cos\phi,0)^{\mathsf T},\nonumber\\
  \hat{\mathbf{p}}^{+}&=(\cos\theta\cos\phi,\cos\theta\sin\phi,-\sin\theta)^{\mathsf T},\nonumber\\
  \hat{\mathbf{p}}^{-}&=(-\cos\theta\cos\phi,-\cos\theta\sin\phi,-\sin\theta)^{\mathsf T}.
  \label{eq:sup-sp-bases}
\end{align}
Let
\begin{equation}
  k_{z1}=\sqrt{(n_1k_0)^2-k_t^2},
  \qquad
  k_{z2}=\sqrt{(n_2k_0)^2-k_t^2},
  \label{eq:sup-kz12}
\end{equation}
with branches chosen to propagate or decay away from the interface; $k_{z1}=k_z$ and $k_{z2}$ are the longitudinal wavenumbers in the incident and substrate media of indices $n_1$ and $n_2$, respectively. For nonmagnetic media, the implementation uses the Fresnel coefficients \cite{Mansuripur1991,HerreraQuintoSu2022}
\begin{align}
  r_s&=\frac{k_{z1}-k_{z2}}{k_{z1}+k_{z2}},
  \label{eq:sup-rs}\\
  r_p&=\frac{n_2^2k_{z1}-n_1^2k_{z2}}{n_2^2k_{z1}+n_1^2k_{z2}}.
  \label{eq:sup-rp}
\end{align}
With the reflected-$p$ basis in \cref{eq:sup-sp-bases}, $r_p(0)=-r_s(0)$ for a dielectric interface. This apparent sign difference is a basis convention; the reconstructed laboratory-frame reflection is the usual scalar normal-incidence result.

The pointwise spectral reflection map is
\begin{equation}
  \mathcal{S}[\widetilde{\mathbf{E}}]
  =r_s\left(\hat{\mathbf{s}}^{\mathsf T}\widetilde{\mathbf{E}}\right)\hat{\mathbf{s}}
  +r_p\left((\hat{\mathbf{p}}^{+})^{\mathsf T}\widetilde{\mathbf{E}}\right)\hat{\mathbf{p}}^{-}.
  \label{eq:sup-reflection-operator}
\end{equation}
It acts on the complete complex angular spectrum, not on component intensities.

The sample need not coincide with the paraxial focal plane, so its displacement must also enter the coherent return phase. For an interface displaced to $z=z_{\mathrm{s}}$, a plane-wave component referenced to the paraxial focal plane first propagates forward to the interface and then backward to an observation plane $z$. With the $\mathrm{e}^{-\mathrm{i}\omega t}$ convention,
\begin{equation}
  \widetilde{\mathbf{E}}_{\mathrm r}^{(-)}(k_x,k_y;z)
  =
  \mathrm{e}^{-\mathrm{i} k_{z1}(z-2z_{\mathrm{s}})}
  \mathcal{S}\!\left[
  \widetilde{\mathbf{E}}_{\mathrm{foc},0}^{(+)}(k_x,k_y)
  \right].
  \label{eq:sup-displaced-interface}
\end{equation}
Here the subscript $\mathrm r$ denotes reflection, and $\widetilde{\mathbf{E}}_{\mathrm{foc},0}^{(+)}$ is the incident focal spectrum referenced to $z=0$. At $z=0$, the interface displacement contributes the angular round-trip factor $\mathrm{e}^{2\mathrm{i} k_{z1}z_{\mathrm{s}}}$. Parallel translation changes this propagation phase but not the local Fresnel coefficients. For the detuning sweep, $z_{\mathrm{s}}$ is chosen once by maximizing the \SI{100}{\nano\metre}-radius excitation proxy at $\Delta d=0$ and then held fixed at all detunings and proxy radii. The camera calibration instead chooses the excitation-maximizing sample plane for each trial detuning, as described in \cref{sec:sup-camera-calibration}; its fitted configuration is not carried into the sweep.

To recover the cloverleaf dependence discussed in the main text, consider a unit $x$-polarized pupil amplitude. The first column of the Richards--Wolf matrix in \cref{eq:sup-rw-matrix-angular}, corresponding to unit $x$-polarized pupil amplitude, can be written as
\begin{equation}
  \mathbf{m}_x^{(+)}=A_{\mathrm{ap}}
  \left(-\sin\phi\,\hat{\mathbf{s}}+\cos\phi\,\hat{\mathbf{p}}^{+}\right).
  \label{eq:sup-mx-sp}
\end{equation}
Combining \cref{eq:sup-reflection-operator,eq:sup-mx-sp} gives
\begin{equation}
  \mathcal{S}[\mathbf{m}_x^{(+)}]
  =A_{\mathrm{ap}}
  \left[-r_s\sin\phi\,\hat{\mathbf{s}}+r_p\cos\phi\,\hat{\mathbf{p}}^{-}\right],
  \label{eq:sup-reflected-mx}
\end{equation}
and hence
\begin{equation}
  \hat{\mathbf{y}}^{\mathsf T}\mathcal{S}[\mathbf{m}_x^{(+)}]
  =-A_{\mathrm{ap}}\left(r_s+r_p\cos\theta\right)\sin\phi\cos\phi.
  \label{eq:sup-Ey-derived}
\end{equation}
\Cref{eq:sup-Ey-derived} is the focal reflected laboratory component before collection. The $y$-polarized column of the backward Richards--Wolf matrix is $\mathbf{m}_y^{(-)}=A_{\mathrm{ap}}(\cos\phi\,\hat{\mathbf{s}}-\sin\phi\,\hat{\mathbf{p}}^{-})$. Applying the pointwise Moore--Penrose pseudoinverse of the backward matrix, denoted by the superscript $\mathrm{MP}$ and derived in \cref{sec:sup-inverse}, therefore gives the crossed return-pupil coefficient that enters the return relay, per unit admitted $x$-pupil amplitude,
\begin{equation}
  \left[\left(\mathbf{M}_{\mathrm{RW}}^{(-)}\right)^{\mathrm{MP}}
  \mathcal{S}[\mathbf{m}_x^{(+)}]\right]_y
  =-\left(r_s+r_p\right)\sin\phi\cos\phi.
  \label{eq:sup-return-pupil-Ey-derived}
\end{equation}
The angular factor is $\tfrac12\sin(2\phi)$ in both planes, establishing the four-lobed field symmetry. For this crossed contribution, propagation through a rotationally symmetric paraxial relay changes the radial profile while preserving the azimuthal dependence. This links the angular-spectrum result to the four lobes observed on the camera. The two radial coefficients vanish at normal incidence and, for the air--glass parameters used here, increase in magnitude across the admitted angular range. This identifies the outer pupil as the dominant source of intrinsic cross-polarized background, consistent with classical high-NA reflection calculations \cite{Mansuripur1991}. The end-to-end calculation uses the full vector reflection and collection maps rather than either scalar coefficient alone.

The small-angle expansion makes the connection to pupil underfilling explicit: it determines how rapidly the crossed amplitude decreases as the illumination is concentrated toward the optical axis.

Because the Fresnel coefficients of an isotropic planar interface are even functions of $\theta$ near normal incidence, write
\begin{align}
  r_s(\theta)&=r_{s0}+r_{s2}\theta^2+\mathcal{O}(\theta^4),\nonumber\\
  r_p(\theta)&=-r_{s0}+r_{p2}\theta^2+\mathcal{O}(\theta^4),\nonumber\\
  \cos\theta&=1-\frac{\theta^2}{2}+\mathcal{O}(\theta^4).
  \label{eq:sup-fresnel-small-angle-expansions}
\end{align}
Here $r_{s0}=r_s(0)$, $r_{s2}=\tfrac12 r_s''(0)$, and $r_{p2}=\tfrac12 r_p''(0)$, with derivatives taken with respect to $\theta$; $\mathcal{O}(\theta^4)$ denotes terms of fourth or higher order as $\theta\to0$. Substitution gives the focal reflected coefficient
\begin{equation}
  r_s(\theta)+r_p(\theta)\cos\theta
  =C_2\theta^2+\mathcal{O}(\theta^4),
  \qquad
  C_2=r_{s2}+r_{p2}+\frac{r_{s0}}{2}.
  \label{eq:sup-fresnel-small-angle-bracket}
\end{equation}
For the same unit admitted $x$-pupil amplitude, write $E_{\mathrm r,y}=\hat{\mathbf{y}}^{\mathsf T}\mathcal{S}[\mathbf{m}_x^{(+)}]$, so that
\begin{equation}
  E_{\mathrm r,y}
  =-\frac{A_{\mathrm{ap}}C_2}{2}\theta^2\sin(2\phi)
  +\mathcal{O}(\theta^4).
  \label{eq:sup-small-angle}
\end{equation}
For the collected-pupil coefficient in \cref{eq:sup-return-pupil-Ey-derived}, the corresponding radial coefficient is $r_s+r_p=(r_{s2}+r_{p2})\theta^2+\mathcal{O}(\theta^4)$. Thus the crossed amplitude has the same quadratic small-angle onset before and after collection, although its radial coefficient differs between the two planes.
The auxiliary Debye-pupil radius $r_{\mathrm{D}}$ and ray angle satisfy $r_{\mathrm{D}}=f\sin\theta$; in physical pupil coordinates, $\theta\simeq r/f_{\mathrm{par}}$ for small angles. Underfilling the pupil therefore reduces the weight of high-angle plane-wave components within the fixed objective aperture. The crossed-field amplitude per unit admitted pupil amplitude scales quadratically with $\theta$ near the axis, while the co-polarized component remains of zeroth order.

The factor $\sin(2\phi)$ also fixes the relative phase: its sign alternates between neighboring lobes, as shown in main-text Fig.~3. For an ideal rotationally symmetric return path, the crossed field has azimuthal harmonic orders $m=\pm2$ in the basis $\mathrm{e}^{\mathrm{i}m\phi}$, whereas the centered SMF fundamental mode is azimuthally symmetric ($m=0$). Their complex overlap vanishes because
\begin{equation}
  \int_0^{2\pi}\sin(2\phi)\,\mathrm{d}\phi=0.
  \label{eq:sup-angular-cancellation}
\end{equation}
This angular cancellation underlies the vanishing ideal SMF coupling of the cloverleaf background discussed in main-text Sec.~3. It depends on the field phase, not merely on the central intensity node. Integrating intensity over an MMF core does not enforce this cancellation, which explains the distinction between SMF and MMF detection made in the main text.

\section{Backward objective map and adjoint collection}
\label{sec:sup-inverse}

The reflection operator of \cref{eq:sup-reflection-operator} produces an actual field propagating toward $-z$. In this section, $\mathcal{R}^{(\pm)}_z$ denotes the Richards--Wolf pupil-to-focus map: it converts the admitted two-component field in the auxiliary Debye pupil into the three-component focal field at axial position $z$, for propagation toward $+z$ or $-z$, respectively. The radial mapping between the physical and Debye pupils and the nominal lens phase $\mathrm{e}^{\mathrm{i}k_0W}$ are treated separately. We first derive collection in the Debye pupil and then transform the collected field back to the physical pupil. To model the reflected field propagating back through the objective, we compute the two-component transverse field in the Debye pupil from the three-component focal angular spectrum. This is a collection problem for the matching backward objective map. It does not invert the Fresnel coefficients: their amplitudes and phases are already part of the reflected field that is being collected.

\subsection{Convention for the backward pupil-to-focus map}

To derive collection using the Richards--Wolf formulation, we first define the pupil-to-focus map for backward-traveling fields. Mind that \enquote{pupil-to-focus} specifies the direction of the calculation, whereas \enquote{backward-traveling} specifies the physical propagation direction toward $-z$: this map mathematically reconstructs the focal field from its returned Debye-pupil representation. The required focus-to-pupil collection map is then obtained as its optical-power adjoint, which, as established below from power preservation, is its inverse on the reachable focal-field subspace. The backward pupil-to-focus map uses the same transverse objective mapping with the opposite longitudinal-field sign. Define
\begin{equation}
  \Lambda_z=\operatorname{diag}(1,1,-1),
  \qquad
  \mathbf{M}_{\mathrm{RW}}^{(-)}=\Lambda_z\mathbf{M}_{\mathrm{RW}}^{(+)}.
  \label{eq:sup-Mminus}
\end{equation}
The backward scalar Debye factor $C^{(-)}$, corresponding to $C^{(+)}$ in \cref{eq:sup-Cdisc-forward}, retains the same global phase at $z=0$ and uses the longitudinal phase appropriate to propagation toward $-z$:
\begin{equation}
  C^{(-)}(k_x,k_y;z)
  =\frac{-\mathrm{i} f}{2\pi k_z}
   \mathrm{e}^{-\mathrm{i} k_1f}\mathrm{e}^{-\mathrm{i} k_zz}
   (\Delta k_x\Delta k_yN_xN_y).
  \label{eq:sup-Cdisc-backward}
\end{equation}
This direction-resolved convention prevents a hidden, $k$-independent phase offset between the forward and return paths.

\subsection{Admitted pupil space and reachable focal-field subspace}

Collection can recover only fields within the objective's angular acceptance. We therefore characterize the admitted pupil field and the focal fields it can generate before defining the collection operator. The Debye-pupil variable is the already admitted field $\mathbf{e}_{\mathrm{pup}}$ defined in \cref{eq:sup-pupil-vector}; the smooth numerical-aperture factor $\Theta$ is therefore part of that field, not a separate operator to be inverted. Let $\mathcal{M}^{(\pm)}$ denote pointwise multiplication by $\mathbf{M}_{\mathrm{RW}}^{(\pm)}$, let $\mathcal{D}^{(\pm)}_z$ multiply by $C^{(\pm)}$, and let $\mathcal{F}^{-1}$ be the centered inverse FFT. On the admitted pupil space, the sampled pupil-to-focus maps are
\begin{equation}
  \mathcal{R}^{(\pm)}_z
  =\mathcal{F}^{-1}\mathcal{D}^{(\pm)}_z\mathcal{M}^{(\pm)}.
  \label{eq:sup-R-factorization}
\end{equation}
The corresponding physically reachable focal-field subspace is
\begin{equation}
  \mathcal{H}_{\mathrm{reach}}^{(\pm)}(z)
  :=\operatorname{range}\!\left(\mathcal{R}^{(\pm)}_z\right).
  \label{eq:sup-reachable-subspace}
\end{equation}
It contains precisely those three-component focal fields that can be obtained from an admitted two-component pupil field by the objective model.

A reflected focal field generated at an interface in the paraxial focal plane is
\begin{equation}
  \mathbf{E}_{\mathrm r}^{(-)}
  =\mathcal{F}^{-1}\mathcal{S}\mathcal{F}
   \mathcal{R}^{(+)}_0\mathbf{e}_{\mathrm{pup}}.
  \label{eq:sup-forward-reflection-chain}
\end{equation}
For a displaced planar interface, the diagonal phase in \cref{eq:sup-displaced-interface} also preserves $(k_x,k_y)$. The Fresnel map and this phase therefore map each admitted plane-wave component propagating toward $+z$ into the corresponding backward-transverse subspace. Hence
\begin{equation}
  \mathbf{E}_{\mathrm r}^{(-)}(z)\in
  \mathcal{H}_{\mathrm{reach}}^{(-)}(z).
  \label{eq:sup-reflected-field-reachable}
\end{equation}
This fact is what makes exact collection possible for the reflected field considered here.

\subsection{Optical-power inner products and the adjoint}

The pupil and focal fields have different sampling and numbers of components. Their comparison must therefore use optical power as the common normalization. We express this with propagation-oriented optical-power inner products in a Hilbert-space framework for classical electromagnetic fields \cite{Jancewicz1993}. For two admitted pupil fields $\mathbf{u}$ and $\mathbf{v}$, define
\begin{equation}
  \langle\mathbf{u},\mathbf{v}\rangle_{\mathrm{pup}}
  =\frac{1}{2Z_{\mathrm{in}}}
   \iint \mathbf{u}^{\mathsf H}\mathbf{v}\,\mathrm{d} x_1\,\mathrm{d} y_1,
  \label{eq:sup-pupil-inner}
\end{equation}
where $Z_{\mathrm{in}}$ is the wave impedance on the pupil side and $\mathsf H$ denotes conjugate transpose. Let $\mathcal{H}_{\mathrm{foc}}^{(\pm)}$ contain source-free focal fields with transverse, propagating angular spectra in half-space $(\pm)$, excluding the grazing boundary $k_z=0$. For $\mathbf{E},\mathbf{F}\in\mathcal{H}_{\mathrm{foc}}^{(\pm)}$, let $\mathbf{H}_{\mathbf{E}}$ and $\mathbf{H}_{\mathbf{F}}$ be the associated magnetic fields, and set $\sigma_{+}=+1$ and $\sigma_{-}=-1$. The propagation-oriented focal inner product is
\begin{equation}
  \langle\mathbf{E},\mathbf{F}\rangle_{\mathrm{foc}}^{(\pm)}
  =\frac{\sigma_{\pm}}{4}
   \iint\!\left[
   \mathbf{E}^{*}\!\times\mathbf{H}_{\mathbf{F}}
   +\mathbf{F}\!\times\mathbf{H}_{\mathbf{E}}^{*}
   \right]\!\cdot\hat{\mathbf{z}}\,\mathrm{d} x\,\mathrm{d} y.
  \label{eq:sup-focal-inner}
\end{equation}
For equal arguments, these inner products give the optical power flowing through the corresponding plane in the propagation direction.

The superscript $\dagger$ denotes the Hilbert-space adjoint with respect to these power inner products. It is defined by
\begin{equation}
  \left\langle
  \mathcal{R}^{(\pm)}_z\mathbf{u},\mathbf{F}
  \right\rangle_{\mathrm{foc}}^{(\pm)}
  =\left\langle
  \mathbf{u},\left(\mathcal{R}^{(\pm)}_z\right)^{\dagger}\mathbf{F}
  \right\rangle_{\mathrm{pup}}
  \label{eq:sup-adjoint-definition}
\end{equation}
for every admitted pupil field $\mathbf{u}$ and every $\mathbf{F}\in\mathcal{H}_{\mathrm{foc}}^{(\pm)}$. The aplanatic factor, Abbe-sine Jacobian, scalar Debye factor, and FFT normalization are chosen so that the lossless objective map preserves optical power \cite{RichardsWolf1959,Foreman2008},
\begin{equation}
  \left\langle
  \mathcal{R}^{(\pm)}_z\mathbf{u},
  \mathcal{R}^{(\pm)}_z\mathbf{v}
  \right\rangle_{\mathrm{foc}}^{(\pm)}
  =\langle\mathbf{u},\mathbf{v}\rangle_{\mathrm{pup}}.
  \label{eq:sup-power-isometry}
\end{equation}
Thus $\mathcal{R}^{(\pm)}_z$ is an isometry from the admitted pupil space onto $\mathcal{H}_{\mathrm{reach}}^{(\pm)}(z)$. The two consequences needed here are
\begin{align}
  \left(\mathcal{R}^{(\pm)}_z\right)^{\dagger}
  \mathcal{R}^{(\pm)}_z&=\mathbf{I},
  \label{eq:sup-left-inverse}\\
  \mathcal{R}^{(\pm)}_z
  \left(\mathcal{R}^{(\pm)}_z\right)^{\dagger}
  &=\Pi_{\mathrm{reach}}^{(\pm)}(z),
  \label{eq:sup-range-projector}
\end{align}
where $\mathbf{I}$ is the identity on the admitted pupil-field space and $\Pi_{\mathrm{reach}}^{(\pm)}(z)$ is the orthogonal projector onto the reachable subspace. The first identity says that applying the pupil-to-focus map and then its power adjoint (focusing and then collecting) returns the admitted pupil field. The second says that, for a general field in $\mathcal{H}_{\mathrm{foc}}^{(\pm)}$, collection retains only the component that the objective can represent. For the Fresnel-generated field in \cref{eq:sup-reflected-field-reachable}, the projector acts as the identity. At the reference plane $z=0$, let $\mathbf{E}_{\mathrm r}^{(-)}$ denote the three-component reflected focal field obtained by inverse Fourier transformation of \cref{eq:sup-displaced-interface} evaluated at $z=0$. For an interface at $z_{\mathrm s}=0$, this reduces to the field in \cref{eq:sup-forward-reflection-chain}; a displaced interface also contributes the round-trip phase specified in \cref{eq:sup-displaced-interface}.
The exact return-pupil field within the stated objective model is
\begin{equation}
  \begin{aligned}
    \mathbf{e}_{\mathrm r,\mathrm{pup}}
    &=\left(\mathcal{R}^{(-)}_0\right)^{\dagger}
      \mathbf{E}_{\mathrm r}^{(-)}\\
    &=\left(\mathcal{R}^{(-)}_0\right)^{\dagger}
      \mathcal{F}^{-1}\!\left\{
        \widetilde{\mathbf{E}}_{\mathrm r}^{(-)}(k_x,k_y;0)
      \right\}.
  \end{aligned}
  \label{eq:sup-reflected-collection}
\end{equation}
Equivalently, collection finds the admitted pupil field that reproduces the same complex reflected focal field under the matching backward pupil-to-focus map:
\begin{equation}
  \mathcal{R}^{(-)}_0\mathbf{e}_{\mathrm r,\mathrm{pup}}
  =\mathcal{R}^{(-)}_0
   \left(\mathcal{R}^{(-)}_0\right)^{\dagger}
   \mathbf{E}_{\mathrm r}^{(-)}
  =\mathbf{E}_{\mathrm r}^{(-)}.
  \label{eq:sup-reflected-reconstruction}
\end{equation}
Such a pupil field exists by \cref{eq:sup-reflected-field-reachable} and is unique because \cref{eq:sup-left-inverse} makes $\mathcal{R}^{(-)}_0$ one-to-one on the admitted pupil space. Power preservation makes this a unitary correspondence between that space and its reachable focal-field subspace; its optical-power adjoint therefore gives the required inverse. The numerical test in \cref{sec:sup-reflected-reconstruction} checks \cref{eq:sup-reflected-reconstruction} for a Fresnel-generated field. The two entries of $\mathbf{e}_{\mathrm r,\mathrm{pup}}$ are the transverse components of $\mathbf{E}_{\mathrm{D,ret}}$ in \cref{eq:sup-debye-to-physical}.

\subsection{Pointwise discrete implementation}

For our numerical implementation, we now express the collection map derived above in terms of the discrete angular-spectrum samples on the computational grid. There the power-adjoint collection operation reduces to an independent two-coefficient reconstruction at each admitted wavevector. For every admitted propagating sample, the two columns of $\mathbf{M}_{\mathrm{RW}}^{(\pm)}$ are orthogonal and have equal squared norm,
\begin{equation}
  \left(\mathbf{M}_{\mathrm{RW}}^{(\pm)}\right)^{\mathsf H}
  \mathbf{M}_{\mathrm{RW}}^{(\pm)}
  =|A_{\mathrm{ap}}|^2\mathbf{I}_2.
  \label{eq:sup-local-column-orthogonality}
\end{equation}
Here $\mathbf{I}_2$ is the $2\times2$ identity matrix. The pointwise Moore--Penrose pseudoinverse of $\mathbf{M}_{\mathrm{RW}}^{(\pm)}$ \cite{Penrose1955} is therefore
\begin{equation}
  \left(\mathbf{M}_{\mathrm{RW}}^{(\pm)}\right)^{\mathrm{MP}}
  =\frac{1}{|A_{\mathrm{ap}}|^2}
  \left(\mathbf{M}_{\mathrm{RW}}^{(\pm)}\right)^{\mathsf H}.
  \label{eq:sup-M-pinverse}
\end{equation}
Given a focal field in $\mathcal{H}_{\mathrm{foc}}^{(\pm)}$, define its centered FFT by
\begin{equation}
  \widetilde{\mathbf{E}}_{\mathrm{foc}}^{(\pm)}
  =\mathcal{F}\!\left\{\mathbf{E}_{\mathrm{foc}}^{(\pm)}\right\}.
  \label{eq:sup-field-fft}
\end{equation}
The discrete collection operation is then
\begin{equation}
  \boxed{\;
  \mathbf{e}_{\mathrm{pup}}(k_x,k_y)
  =\left(\mathbf{M}_{\mathrm{RW}}^{(\pm)}\right)^{\mathrm{MP}}
   \frac{\widetilde{\mathbf{E}}_{\mathrm{foc}}^{(\pm)}(k_x,k_y)}
   {C^{(\pm)}(k_x,k_y;z)}
  \;},
  \label{eq:sup-inverse-final}
\end{equation}
with zero output outside the implemented admitted support $\Omega_{\Theta}$ and the analytic on-axis limit of \cref{eq:sup-rw-axis-limit}. In operator notation, with $\left(\mathcal{M}^{(\pm)}\right)^{\mathrm{MP}}$ acting pointwise by $\left(\mathbf{M}_{\mathrm{RW}}^{(\pm)}\right)^{\mathrm{MP}}$,
\begin{equation}
  \left(\mathcal{R}^{(\pm)}_z\right)^{\dagger}
  =\left(\mathcal{M}^{(\pm)}\right)^{\mathrm{MP}}
   \left(\mathcal{D}^{(\pm)}_z\right)^{-1}\mathcal{F}.
  \label{eq:sup-R-adjoint}
\end{equation}
The division by $C^{(\pm)}$ removes the scalar Debye factor of the objective, and the pseudoinverse converts the backward-transverse three-component vector into its two pupil coefficients. Neither operation divides by $r_s$ or $r_p$, so the Fresnel response remains in the recovered return field.

\Cref{eq:sup-inverse-final} returns the admitted, windowed Debye-pupil field $\mathbf{e}_{\mathrm{pup}}=[\Theta E_x^{\mathrm{pup}},\Theta E_y^{\mathrm{pup}}]^{\mathsf T}$. Dividing by a soft $\Theta$ near the pupil edge is ill-conditioned and is not part of the physical propagation chain. For a diagnostic reapplication of the public focusing routine, the test first recovers the underlying coefficients using that routine's guarded dewindowing option, after which the focusing routine applies its numerical-aperture window once. For propagation through the return apparatus, the admitted field $\mathbf{E}_{\mathrm{D,ret}}$ is instead converted directly to the physical relay-side coordinates:
\begin{equation}
  \begin{aligned}
    \mathbf{E}_{\mathrm{phys,ret}}(\mathbf{r}_{\mathrm{phys}})
    &=\mathrm{e}^{\mathrm{i}k_0W(r)}\sqrt{J(r)}\,
      \mathbf{E}_{\mathrm{D,ret}}(\mathbf{r}_{\mathrm{D}})\\
    &=\mathrm{e}^{\mathrm{i}k_0W(r)}\sqrt{J(r)}
      \begin{bmatrix}
        [\mathbf{e}_{\mathrm r,\mathrm{pup}}(\mathbf{r}_{\mathrm{D}})]_x\\
        [\mathbf{e}_{\mathrm r,\mathrm{pup}}(\mathbf{r}_{\mathrm{D}})]_y\\
        0
      \end{bmatrix}.
  \end{aligned}
  \label{eq:sup-debye-to-physical}
\end{equation}
Here $\mathbf{e}_{\mathrm r,\mathrm{pup}}$ is expressed in Debye-pupil coordinates using \cref{eq:sup-abbe-map}; its numerical-aperture window is already included. The subscript $\mathrm{ret}$ denotes the returned field; the coordinates, area Jacobian $J$, and optical-path difference $W$ are defined in \cref{sec:sup-rw-forward}. Together with \cref{eq:sup-physical-to-debye}, this amplitude Jacobian preserves $\int|\mathbf{E}|^2\,\mathrm{d}^2r$ in the continuous limit. The factor $\mathrm{e}^{+\mathrm{i}k_0W(r)}$ represents the nominal lens phase acquired on the physical return pass. The forward transformation in \cref{eq:sup-physical-to-debye} contains the same phase factor, so the two physical passes contribute with the same sign. Replacing the return factor by $\mathrm{e}^{-\mathrm{i}k_0W(r)}$ would instead give the mathematical inverse of \cref{eq:sup-physical-to-debye}, cancelling its forward lens phase.

Explicit backward propagation is present in earlier inverse-design work, where a prescribed target focal field is propagated to an input or pupil plane \cite{Chen2016,Zang2022}; classical high-NA reflection calculations have also propagated fields through a reflector and the return objective \cite{Mansuripur1991,Kim2018,Wu2019}. For a single specified detector mode, Lorentz reciprocity gives the same coupling amplitude by launching that mode backward through a reciprocal system \cite{Weise2002,Potton2004}. We retain explicit collection and relay propagation because the camera, MMF-core, and SMF observables require the returned field rather than only one modal amplitude. The distinction of the present requirement is the numerically matched, phase-coherent collection of an actual Fresnel-generated field on the same Cartesian grids, embedded in the complete polarization- and detector-resolved microscope model.

\section{Polarization optics and fiber detection}
\label{sec:sup-detection}

Debye collection followed by the radial map returns the admitted field to the physical objective pupil, after which the return relay carries it to the polarization optics and the selected detector. This section specifies how those final stages convert the coherent vector field into the SMF and MMF metrics used in the main text.

After objective collection, the folded physical return arm is represented computationally by an unfolded downstream coordinate $\zeta$; positive propagation distances in that relay follow increasing $\zeta$. This unfolding does not change the laboratory-frame Fresnel bases or the round-trip phase in \cref{eq:sup-displaced-interface}. A fixed transverse parity introduced by the physical folds is absorbed into camera registration and does not change the centered circular-power or centered even-mode coupling metrics; an apparatus-specific parity would have to be restored for pixel-registered asymmetric fields.

\subsection{Jones elements}

The analyzer transmits the crossed field generated by the optical round trip while rejecting the much stronger co-polarized return. Its finite extinction also allows a small co-polarized contribution to reach the detector. At the relay plane, transverse polarization elements are represented by $2\times2$ Jones matrices. A linear polarizer transmitting along the unit vector $\mathbf{a}=(\cos\alpha,\sin\alpha)^{\mathsf T}$, with axis angle $\alpha$ measured from $+x$ toward $+y$, is
\begin{equation}
  \mathbf{J}_{\mathrm{pol}}(\alpha)=\mathbf{a}\mathbf{a}^{\mathsf T}.
  \label{eq:sup-polarizer}
\end{equation}
A linear retarder with fast-axis angle $\alpha$ and retardance $\delta$ is
\begin{equation}
  \mathbf{J}_{\mathrm{ret}}(\alpha,\delta)
  =\mathbf{R}(\alpha)
   \begin{bmatrix}1&0\\0&\mathrm{e}^{\mathrm{i}\delta}\end{bmatrix}
   \mathbf{R}(-\alpha),
  \qquad
  \mathbf{R}(\alpha)=
  \begin{bmatrix}\cos\alpha&-\sin\alpha\\\sin\alpha&\cos\alpha\end{bmatrix}.
  \label{eq:sup-retarder}
\end{equation}
Within the fixed transverse basis, this ideal linear-retarder matrix is symmetric, so the same matrix applies on the reverse pass. This implementation is consistent with reciprocity for the ideal element under the stated basis convention \cite{Potton2004}.

Finite polarizer or PBS extinction is implemented at the field-amplitude level. If $\Gamma_{\mathrm{pol}}$ is an intensity extinction ratio, the nominally rejected amplitude is multiplied by $\Gamma_{\mathrm{pol}}^{-1/2}$. Thus $\Gamma_{\mathrm{PBS}}=10^8$ corresponds to a rejected-to-transmitted amplitude ratio of $10^{-4}$. The modeled pass-axis intensity transmission is $0.90$; its common amplitude factor $\sqrt{0.90}$ cancels in the normalized detuning curves.

Within this transverse-Jones approximation, the pre-element longitudinal component is discarded after applying the Jones matrix; the subsequent vector angular-spectrum projector reconstructs the transverse Maxwell field. A fully angle-resolved polarizer model is unnecessary at the weakly converging analyzer plane.

These matrices define the available Jones-element implementation. In the simulations reported here, only the finite-extinction crossed PBS/analyzer is applied explicitly. The experimentally adjusted quarter-wave plate (QWP) and Glan--Taylor polarizer settings are absorbed into the selected input and analyzer bases and are not independently fitted.

\subsection{Single-mode fiber}

The subscript $\mathrm{det}$ denotes the detector or fiber-facet plane, and $E_{\mathrm{det},j}$, $j\in\{x,y,z\}$, denotes a field component there. For the weakly guiding SMF, the fundamental mode at the facet is represented by a scalar Gaussian profile $u_0(x,y)$ with the model MFD in \cref{tab:sup-parameters}. The background calculation is performed after the crossed analyzer and evaluates the transmitted $y$ component. Its overlap amplitude and normalized efficiency are
\begin{align}
  a_{\mathrm{bg}}&=\iint u_0^*(x,y)E_{\mathrm{det},y}(x,y)\,\mathrm{d} x\,\mathrm{d} y,
  \label{eq:sup-smf-amplitude}\\
  \eta_{\mathrm{SMF}}^{(y)}&=
  \frac{|a_{\mathrm{bg}}|^2}
  {\left(\iint|u_0|^2\,\mathrm{d} x\,\mathrm{d} y\right)
   \left(\iint|E_{\mathrm{det},y}|^2\,\mathrm{d} x\,\mathrm{d} y\right)}.
  \label{eq:sup-smf-efficiency}
\end{align}
This scalar overlap is the weak-guidance, paraxial approximation used at the fiber facet \cite{Benelajla2021}. For a centered cloverleaf field proportional to $\sin(2\phi)$ and a radially symmetric $u_0$, the angular integral vanishes. The fiber therefore rejects the ideal field by complex modal orthogonality even though the field has finite intensity away from the center. In a separate operational SMF test, positive telescope detuning in the underfilled-pupil regime, followed by reoptimization of the coupling and QWP, improved the measured laser suppression from approximately $5.5$ to at least $7.5$ orders of magnitude. Because multiple settings were reoptimized, this supporting observation is consistent with the proposed mechanism but is not an isolated detuning-only validation.

\subsection{Multimode fiber}

The MMF experiment in main-text Sec.~6 admits higher-order spatial content and therefore probes the accepted background without relying on the exact cancellation of a centered SMF mode. Its observable remains end to end: it combines generation, return propagation, polarization filtering, and finite-core acceptance rather than isolating background generation. An ideal finite-core bucket model would integrate the propagation-oriented axial Poynting flux,
\begin{equation}
  P_{\mathrm{core}}^{(S)}=
  \iint_{x^2+y^2\le a^2}\sigma S_z(x,y)\,\mathrm{d} x\,\mathrm{d} y,
  \label{eq:sup-mmf-poynting}
\end{equation}
where $a$ is the core radius and $\sigma=\pm1$ selects the sign of power flowing toward the detector. All fields in these MMF integrals are evaluated at the fiber-facet plane; the $\mathrm{det}$ label is suppressed. The MMF sweep instead uses the encircled electric-field metric
\begin{equation}
  Q_{\mathrm{MMF}}^{(E)}=
  \frac{1}{2Z_{\mathrm{det}}}
  \iint_{x^2+y^2\le a^2}
  \left(|E_x|^2+|E_y|^2+|E_z|^2\right)\,\mathrm{d} x\,\mathrm{d} y.
  \label{eq:sup-mmf-power}
\end{equation}
Here $Z_{\mathrm{det}}$ is the wave impedance in the fiber-facet medium. For a locally transverse, weakly converging field, \cref{eq:sup-mmf-power} approximates the axial power intercepted by the core; away from that limit it is an electric-field norm rather than an exact Poynting-flux integral. The model also assumes that the angular spectrum entering the geometric core lies within the MMF acceptance NA and does not resolve individual guided modes. These approximations are adequate for the present normalized finite-core comparison, but the metric is not an absolute MMF coupling efficiency. Neither metric imposes cancellation between opposite-phase lobes.

\subsection{Local-excitation and background metrics}
\label{sec:sup-metrics}

The suppression curves in main-text Fig.~6 compare how much background reaches the MMF core with how much excitation remains near the sample center. With the detection model specified, this comparison uses one forward-excitation metric and one returned-background metric. The local-excitation proxy is the forward power through a disk of radius $r_{\mathrm{sig}}$ in the sample plane $z=z_{\mathrm{s}}$,
\begin{equation}
  P_{\mathrm{sig}}(\Delta d)
  =\iint_{x^2+y^2\le r_{\mathrm{sig}}^2}S_z^{(+)}(x,y;\Delta d)\,\mathrm{d} x\,\mathrm{d} y.
  \label{eq:sup-signal-proxy}
\end{equation}
Numerically, the discrete sum approximation to \cref{eq:sup-signal-proxy} is divided by the fixed number of selected pixels before storage; this detuning-independent factor cancels in the normalized curve. The implemented background metric is $P_{\mathrm{bg}}\equiv Q_{\mathrm{MMF}}^{(E)}$ after the complete return path and polarization filtering, including the small co-polarized leakage allowed by the finite analyzer extinction. The dimensionless background-per-excitation metric is
\begin{equation}
  \mathcal{J}(\Delta d)
  =\frac{P_{\mathrm{bg}}(\Delta d)/P_{\mathrm{bg}}(0)}
  {P_{\mathrm{sig}}(\Delta d)/P_{\mathrm{sig}}(0)}.
  \label{eq:sup-J}
\end{equation}
This definition matches the independent normalization of the signal and background curves at $\Delta d=0$. It compares the implemented relative metrics and does not convert the local-excitation proxy or the finite-core electric-field metric into an absolute predicted experimental peak-to-background ratio, $\mathrm{PBR}_{\mathrm{op}}$ (defined in \cref{eq:sup-pbr}). Within the linear model, rescaling the incident power by $P_{\mathrm{sig}}(0)/P_{\mathrm{sig}}(\Delta d)$ restores the reference local-excitation proxy; after this rescaling, the accepted background relative to its collimated-reference value is exactly $\mathcal{J}(\Delta d)$. Thus $\mathcal{J}$ compares the accepted background at equal restored local excitation.

To check whether using the electric-field proxy for the MMF background changes this comparison, we also evaluate the axial Poynting flux through the same core. At seven representative detunings on a $1024^2$, \SI{70}{\milli\metre} grid, direct evaluation of \cref{eq:sup-mmf-poynting} changes the background-per-excitation metric $\mathcal{J}$ by at most $1.40\times10^{-4}$ relative to the electric-field proxy, and by $2.99\times10^{-5}$ at $\Delta d=\SI{0.50}{\milli\metre}$. Any negative-$S_z$ contribution inside the core is below $1.2\times10^{-11}$ of the integrated absolute flux.

\section{Telescope detuning and pupil underfilling}
\label{sec:sup-telescope}

The preceding sections define how a given pupil field generates background and how much of that background reaches the detector. We now connect this calculation to the experimental control parameter $\Delta d$. The thin-lens estimate below explains the sign and broad detuning scale of the suppression in main-text Sec.~5; the full propagation model accounts for diffraction and finite-core acceptance. For an ideal collimated input to two thin lenses with equal focal length $f_{\mathrm{tel}}=f_1=f_2$ and separation $D=2f_{\mathrm{tel}}+\Delta d$, the intermediate focus produced by the first lens lies $f_{\mathrm{tel}}+\Delta d$ before the second lens. Writing $s_2$ for the signed output-focus distance from the second lens, positive toward the objective, the thin-lens equation gives
\begin{equation}
  \frac{1}{f_{\mathrm{tel}}}
  =\frac{1}{f_{\mathrm{tel}}+\Delta d}+\frac{1}{s_2},
  \label{eq:sup-thin-lens}
\end{equation}
so
\begin{equation}
  s_2=\frac{f_{\mathrm{tel}}(f_{\mathrm{tel}}+\Delta d)}{\Delta d}.
  \label{eq:sup-telescope-focus}
\end{equation}
Positive $\Delta d$ gives a real output focus after the second lens and therefore a converging output beam; negative $\Delta d$ gives a virtual focus and a diverging output beam. The model uses Gaussian-beam ABCD propagation rather than only \cref{eq:sup-telescope-focus}, so it retains the beam radius and wavefront curvature at the objective.

In the implementation, the ABCD output field is specified in the plane one focal length $f_{\mathrm{tel}}$ after the second telescope lens, and the subsequent modeled distance to the objective is $L=\SI{1.28}{\metre}$. The output focus approaches the objective when $s_2-f_{\mathrm{tel}}\simeq L$, giving
\begin{equation}
  \Delta d\simeq\frac{f_{\mathrm{tel}}^2}{L}
  =\SI{0.504}{\milli\metre}.
  \label{eq:sup-telescope-geometric-scale}
\end{equation}
Here the telescope focus controls the beam radius at the objective, which subsequently forms the sample illumination from the reduced angular spectrum. This thin-lens estimate agrees with the broad suppression near \SI{0.5}{\milli\metre}; the fine superimposed oscillations in the finite-core background near this broad suppression arise from diffraction at the \SI{10}{\milli\metre} cleanup aperture in the excitation path and coherent interference at the detector. These diffraction-induced oscillations produce additional narrow local minima on the lower-detuning side of the broad suppression. Opening the cleanup aperture in control calculations strongly reduces this fine structure and lowers the broad minimum. Larger oscillations at smaller positive detunings persist and also reflect the detuning-dependent finite-core acceptance.

In the geometry used here, the positive branch reduces the illuminated objective radius. This has two separable consequences:
\begin{enumerate}[label=(\roman*)]
  \item it reduces the weight of the high-angle plane-wave components that drive \cref{eq:sup-Ey-derived}; and
  \item it changes the transverse scale of the returned field at the final coupling optic, reducing the residual fraction intercepted by the finite MMF core.
\end{enumerate}
The first effect is detector independent and reduces background generation, while the second changes detector acceptance. The simulated and measured observables reported here contain both effects.

The experimental comparison concerns the broad positive-detuning suppression. The sweep model does not include measured telescope tilt, lens decentering, objective coma, sample tilt, or fiber-offset drift. The observed optimum at $\Delta d\approx$\SIrange{0.40}{0.45}{\milli\metre} is therefore interpreted as qualitative agreement in sign and scale, not as a parameter-free fit.

\section{Experimental data analysis and camera-image calibration}
\label{sec:sup-comparisons}

The model is compared with experiment in two complementary ways: the MMF sweep tests the positive-detuning operating regime (main-text Sec.~6), while the camera image tests the spatial structure of the cloverleaf background (main-text Sec.~3). This section gives the data analysis and calibration procedures needed to interpret those comparisons alongside the metrics in \cref{sec:sup-detection}.

\subsection{MMF data reduction}

The gold nanorods (AuNRs) on glass described in main-text Sec.~2 provide coherent test scatterers. Their dimensions are not fitted parameters in the geometric-suppression model: the simulated $P_{\mathrm{sig}}$ is the local-excitation proxy defined in \cref{eq:sup-signal-proxy}, while the experimental peak rate is extracted from the measured scan as follows.

During the experimental detuning sweep in steps of $\SI{0.02}{\milli\metre}$, the incident laser power was adjusted between settings while a faint AuNR feature was tracked. Consequently, the count-rate panel (main-text Fig.~8(a)) documents that acquisition protocol rather than an absolute suppression curve. Within a local region of interest, the feature is fitted as
\begin{equation}
  R_{\mathrm{fit}}(x,y)=B_{\mathrm{fit}}+b_x(x-x_0)+b_y(y-y_0)
  +A_{\mathrm{fit}}\exp\!\left[-\frac{(x-x_0)^2}{2\sigma_x^2}
  -\frac{(y-y_0)^2}{2\sigma_y^2}\right],
  \label{eq:sup-pbr-fit}
\end{equation}
where $R_{\mathrm{fit}}$ is the fitted count-rate map, $(x_0,y_0)$ is the fitted center in the scan coordinates, $A_{\mathrm{fit}}$ is the Gaussian amplitude above background, $B_{\mathrm{fit}}$ is the fitted background at that center, and $\sigma_x,\sigma_y$ are the Gaussian standard deviations along $x,y$. The operational peak count rate is the fitted value at the Gaussian center, $S=R_{\mathrm{fit}}(x_0,y_0)=A_{\mathrm{fit}}+B_{\mathrm{fit}}$, and $b_x,b_y$ are the optional background slopes (both vanish for a constant-background fit). The local background rate $B$ entering the reported estimator is estimated independently from a nearby local-background region. The operational peak-to-background ratio plotted in main-text Fig.~8(b) is
\begin{equation}
  \mathrm{PBR}_{\mathrm{op}}=\frac{S}{B}.
  \label{eq:sup-pbr}
\end{equation}
The plotting input retains archived one-standard-deviation uncertainties $\sigma_S$ and $\sigma_B$. The displayed one-standard-deviation uncertainty $\sigma_{\mathrm{PBR}_{\mathrm{op}}}$ uses the zero-covariance first-order approximation \cite{JCGM1002008}
\begin{equation}
  \sigma_{\mathrm{PBR}_{\mathrm{op}}}^2=
  \frac{\sigma_S^2}{B^2}+\frac{S^2\sigma_B^2}{B^4}.
  \label{eq:sup-pbr-uncertainty}
\end{equation}
Because the detected feature contains coherent interference between the AuNR-scattered field and residual laser field, the difference $S-B$ is not an isolated AuNR-scattered power.

\subsection{Camera-image calibration}
\label{sec:sup-camera-calibration}

The camera comparison tests whether the model reproduces the spatial structure of the intrinsic cross-polarized background. Since the experimental telescope reference and camera plane are not known exactly, an effective detuning and a camera-plane offset are calibrated against the image. Independent intensity normalization makes this a comparison of spatial distributions rather than absolute background levels.

The experimental image in main-text Fig.~4 (left) was recorded with a monochrome CMOS camera (Thorlabs CS165MU/M). The camera comparison uses a fixed experimental center at $(714.75,563.25)$ pixels, a $75\times75$-pixel crop, a camera-pixel pitch of \SI{3.45}{\micro\metre}, and a fixed $2^\circ$ rotation of the simulated image. The simulation is integrated over each camera pixel using a $5\times5$ sub-pixel quadrature. For the calibration objective, the experimental crop is averaged over the four quarter-turn rotations ($0^\circ$, $90^\circ$, $180^\circ$, $270^\circ$) of the $C_4$ group. This isolates the fourfold-symmetric part of the measured pattern for comparison with the centered model. The experimental and simulated intensities are normalized independently. We maximize the mean-subtracted Pearson correlation of their square roots, denoted $C_{C_4}$. These square roots are nonnegative amplitude magnitudes derived from intensity; the calibration uses no measured optical phase. The raw registered experimental crop, rather than its $C_4$ average, is shown in the comparison.

Here $\Delta d_{\mathrm{eff}}$ is the effective telescope detuning, and $z_{\mathrm{cam}}$ is the camera-plane offset from the geometric focus of the camera lens. For every trial $\Delta d_{\mathrm{eff}}$, $z_{\mathrm{s}}$ is chosen by maximizing the modeled local-excitation proxy within \SIrange{-10}{8}{\micro\metre} of the paraxial focal plane. The $1024^2$ search evaluates 567 combinations over $\Delta d_{\mathrm{eff}}=$\SIrange{0}{0.24}{\milli\metre} and $z_{\mathrm{cam}}=$\SIrange{3}{11}{\milli\metre}, with denser sampling near the maximum. Nine neighboring combinations are then recomputed at $2048^2$. The interior optimum gives $\Delta d_{\mathrm{eff}}=\SI{0.184}{\milli\metre}$, $z_{\mathrm{s}}=\SI{-6.33}{\micro\metre}$, and $z_{\mathrm{cam}}=\SI{8.10}{\milli\metre}$, with $C_{C_4}=0.9770$; these $2048^2$ parameters generate the displayed comparison. The fixed prescription-derived pupil geometry and lens phase are not fitted to the image.

\section{Numerical self-consistency and external benchmark}
\label{sec:sup-verification}

The weak crossed field and its interference at the detector depend on consistent polarization bases, phase conventions, and power normalization throughout the model. The checks below first test whether the implemented focusing, reflection, and collection operations satisfy their defining identities. We then examine the sampling and model assumptions relevant to the detuning curves and compare the focusing and reflection calculations with published results. These checks address different questions: recovery of a known field to numerical precision establishes operator consistency, whereas grid sensitivity and the external benchmark assess other limits of the calculation. Except where specified otherwise, the archived Richards--Wolf tests use $4096\times4096$ grids with $\lambda_0=\SI{785}{\nano\metre}$, $\mathrm{NA}=0.680215$, auxiliary $f=\SI{3.1}{\milli\metre}$, $n_1=1.0$, and $n_2=1.53$. 

\subsection{Forward focus followed by adjoint collection}

This first check asks whether focusing and collecting with the matching map recover the original admitted pupil field, including its complex phase. It tests \cref{eq:sup-left-inverse} without reflection and therefore checks the numerical pairing of the two maps.

For an admitted pupil field $\mathbf{e}_{\mathrm{pup}}$, define
\begin{equation}
  \mathbf{E}_{\mathrm{foc}}=\mathcal{R}^{(+)}_0\mathbf{e}_{\mathrm{pup}},
  \qquad
  \mathbf{e}_{\mathrm{rec}}=\left(\mathcal{R}^{(+)}_0\right)^{\dagger}\mathbf{E}_{\mathrm{foc}}.
  \label{eq:sup-test1-chain}
\end{equation}
In the discrete errors below, sums run over the relevant grid samples, $|\mathbf{v}|^2$ is the sum of squared component magnitudes, and $\|\cdot\|_2$ denotes the corresponding Euclidean norm over samples and components. The normalized mean-squared error (NMSE) over the admitted field is
\begin{equation}
  \epsilon_{\mathrm{inv}}=
  \frac{\sum\left|\mathbf{e}_{\mathrm{rec}}-\mathbf{e}_{\mathrm{pup}}\right|^2}
  {\sum\left|\mathbf{e}_{\mathrm{pup}}\right|^2}.
  \label{eq:sup-inverse-nmse}
\end{equation}
Deterministic tests for an $x$-polarized Gaussian, its $y$-polarized analogue, and a random complex two-component pupil give, in each case,
\begin{equation}
  \epsilon_{\mathrm{inv}}<2.5\times10^{-31},
  \label{eq:sup-test1-results}
\end{equation}
which is at the double-precision roundoff floor.

\subsection{Adjoint identity}

Recovering an admitted field does not by itself test how collection handles light outside the objective's angular acceptance. We therefore add a plane-wave component outside that acceptance and check both the optical-power adjoint identity and removal of the noncollectable component.

In this test, $\mathcal{R}=\mathcal{R}^{(+)}_0$ and $\langle\cdot,\cdot\rangle_{\mathrm{foc}}=\langle\cdot,\cdot\rangle_{\mathrm{foc}}^{(+)}$. For a deterministic admitted pupil field $\mathbf{u}$, the focal test field is $\mathbf{F}=\mathcal{R}\mathbf{u}+\mathbf{F}_{\perp}$, where $\mathbf{F}_{\perp}$ is a transverse propagating plane-wave component outside the implemented objective support. The defining adjoint identity is tested as
\begin{equation}
  \epsilon_{\mathrm{adj}}=
  \frac{\left|
  \langle\mathcal{R}\mathbf{u},\mathbf{F}\rangle_{\mathrm{foc}}
  -\langle\mathbf{u},\mathcal{R}^{\dagger}\mathbf{F}\rangle_{\mathrm{pup}}
  \right|}
  {\max\!\left(
  |\langle\mathcal{R}\mathbf{u},\mathbf{F}\rangle_{\mathrm{foc}}|,
  |\langle\mathbf{u},\mathcal{R}^{\dagger}\mathbf{F}\rangle_{\mathrm{pup}}|
  \right)}.
  \label{eq:sup-power-adjoint-residual}
\end{equation}
The range-projector error is evaluated independently as
\begin{equation}
  \epsilon_{\mathrm{proj}}=
  \frac{\|\mathcal{R}\mathcal{R}^{\dagger}\mathbf{F}
  -\mathcal{R}\mathbf{u}\|_2^2}
  {\|\mathcal{R}\mathbf{u}\|_2^2}.
  \label{eq:sup-range-projector-residual}
\end{equation}
The numerical test gives
\begin{equation}
  \epsilon_{\mathrm{adj}}=3.57\times10^{-16},
  \qquad
  \epsilon_{\mathrm{proj}}=3.99\times10^{-31}.
  \label{eq:sup-power-adjoint-result}
\end{equation}
These residuals test both the defining adjoint identity for a focal field outside the reachable subspace and rejection of its noncollectable component, to double-precision accuracy.

\subsection{Reflected-field collection followed by the pupil-to-focus map}
\label{sec:sup-reflected-reconstruction}

This check evaluates the reconstruction identity in \cref{eq:sup-reflected-reconstruction} for an interface at $z_{\mathrm s}=0$. The forward Richards--Wolf map and Fresnel reflection generate a backward-traveling focal field; collecting that field and applying the matching backward pupil-to-focus map must reproduce the same complex field. This reconstruction is a numerical consistency check.

A nontrivial reflected focal field at $z=0$, denoted here by $\mathbf{E}_{\mathrm r}\equiv\mathbf{E}_{\mathrm r}^{(-)}$, is generated as
\begin{equation}
  \mathbf{E}_{\mathrm r}=\mathcal{F}^{-1}\mathcal{S}\mathcal{F}
  \mathcal{R}^{(+)}_0\mathbf{e}_{\mathrm{pup}}.
  \label{eq:sup-test2-reflected}
\end{equation}
It is collected and then mapped back to the focal region with the matching backward map,
\begin{equation}
  \mathbf{E}_{\mathrm{round}}
  =\mathcal{R}^{(-)}_0
   \left(\mathcal{R}^{(-)}_0\right)^{\dagger}
   \mathbf{E}_{\mathrm r}.
  \label{eq:sup-test2-round}
\end{equation}
The relative squared error and global overlap phase are
\begin{align}
  \epsilon_{\mathrm{RT}}&=
  \frac{\sum|\mathbf{E}_{\mathrm{round}}-\mathbf{E}_{\mathrm r}|^2}
  {\sum|\mathbf{E}_{\mathrm r}|^2},
  \label{eq:sup-roundtrip-error}\\
  \varphi_{\mathrm{RT}}&=
  \arg\!\left(\sum\mathbf{E}_{\mathrm r}^{\mathsf H}\mathbf{E}_{\mathrm{round}}\right).
  \label{eq:sup-roundtrip-phase}
\end{align}
For $n_1=1.0$, $n_2=1.53$, and reflection at the focal plane,
\begin{equation}
  \epsilon_{\mathrm{RT}}<2.4\times10^{-30},
  \qquad
  |\varphi_{\mathrm{RT}}|<1.0\times10^{-16}\ \mathrm{rad}.
  \label{eq:sup-test2-results}
\end{equation}
A separate check in the same run reflects a single off-axis plane-wave component with pure $s$ or $p$ polarization and compares the result with the corresponding analytic Fresnel action in \cref{eq:sup-reflection-operator}. The relative field error is below $3.0\times10^{-16}$. Together, these tests verify the local Fresnel action, backward basis, global phase convention, and range identity. Inequalities are reported for roundoff-level quantities because their final digits depend on the numerical library and execution order.

\subsection{Power conservation}

A focusing map could reproduce field shapes while carrying an incorrect overall normalization. We therefore compare the optical power admitted by the pupil with the axial Poynting flux through the focal plane. The comparison concerns the lossless Richards--Wolf pupil-to-focus map, before sample reflection and detection losses.

The apertured pupil power is
\begin{equation}
  P_{\mathrm{pup}}=\frac{1}{2Z_{\mathrm{in}}}
  \iint\left(|\Theta E_x^{\mathrm{pup}}|^2+|\Theta E_y^{\mathrm{pup}}|^2\right)\,\mathrm{d} x_1\,\mathrm{d} y_1.
  \label{eq:sup-pupil-power}
\end{equation}
The focal power is obtained from \cref{eq:sup-poynting},
\begin{equation}
  P_{\mathrm{foc}}=\iint S_z(x,y)\,\mathrm{d} x\,\mathrm{d} y.
  \label{eq:sup-focal-power}
\end{equation}
The reported run gives
\begin{equation}
  \frac{P_{\mathrm{foc}}}{P_{\mathrm{pup}}}=1.00000000,
  \qquad
  \left|\frac{P_{\mathrm{foc}}}{P_{\mathrm{pup}}}-1\right|<1.0\times10^{-15}.
  \label{eq:sup-power-result}
\end{equation}
This check jointly tests the aplanatic factor, coordinate Jacobian, Debye multiplier, FFT normalization, and magnetic-field reconstruction.

\subsection{Pupil-grid and local-excitation-proxy sensitivity}

The operator identities above do not establish convergence of the detuning curve. Here we ask whether increasing the pupil-grid resolution or changing the radius used to define local excitation changes the predicted minimum of the background-per-excitation metric. Full sweeps with the prescribed radial geometry and lens phase, $L_x=L_y=\SI{70}{\milli\metre}$, and 501 points over $\Delta d=$\SIrange{-1}{1}{\milli\metre} give the five-point quadratic estimates in \cref{tab:sup-sweep-refinement}. Every sweep includes the exact $\Delta d=0$ normalization point and has a detuning step of \SI{0.004}{\milli\metre}.

\begin{table}[H]
\centering
\caption{Full-sweep refinement around the lowest sampled value for the prescribed objective. Each row is normalized to the matching $\Delta d=0$ calculation. The first two numerical columns, $\Delta d_{\min}$ and $\mathcal{J}_{\min}$, are the detuning and value of the local five-point quadratic minimum estimate; the last column is evaluated directly at the sampled detuning.}
\label{tab:sup-sweep-refinement}
\begin{tabular}{lccc}
\toprule
Grid or proxy radius & $\Delta d_{\min}$ (\si{\milli\metre}) &
$\mathcal{J}_{\min}$ & $\mathcal{J}(\SI{0.50}{\milli\metre})$ \\
\midrule
$1024^2$, $r_{\mathrm{sig}}=\SI{100}{\nano\metre}$ & 0.339868 & $2.27387\times10^{-5}$ & $2.78095\times10^{-5}$ \\
$2048^2$, $r_{\mathrm{sig}}=\SI{100}{\nano\metre}$ & 0.373926 & $2.01307\times10^{-5}$ & $3.35475\times10^{-5}$ \\
$4096^2$, $r_{\mathrm{sig}}=\SI{50}{\nano\metre}$ & 0.374266 & $1.98705\times10^{-5}$ & $3.08255\times10^{-5}$ \\
$4096^2$, $r_{\mathrm{sig}}=\SI{100}{\nano\metre}$ & 0.374265 & $1.94487\times10^{-5}$ & $3.01600\times10^{-5}$ \\
$4096^2$, $r_{\mathrm{sig}}=\SI{200}{\nano\metre}$ & 0.374264 & $1.76653\times10^{-5}$ & $2.73498\times10^{-5}$ \\
$4096^2$, $r_{\mathrm{sig}}=\SI{300}{\nano\metre}$ & 0.374263 & $1.48427\times10^{-5}$ & $2.29145\times10^{-5}$ \\
\bottomrule
\end{tabular}
\end{table}

At fixed $4096^2$ sampling, varying the proxy radius changes the value of $\mathcal{J}$ appreciably more than the fitted minimum position. 

\subsection{Dependence on assumed analyzer extinction}

The reported curve uses the modeled PBS intensity extinction $\Gamma_{\mathrm{PBS}}=10^8$, which was not fitted from the detuning-sweep data. The predicted background level at strong suppression depends on this assumed extinction: the residual co-polarized contribution transmitted by the analyzer scales as $\Gamma_{\mathrm{PBS}}^{-1}$ in intensity.

\subsection{Mansuripur high-NA benchmark}

This comparison tests whether the vectorial focusing and reflection calculation reproduces established polarization-conversion results beyond its internal operator identities. We use two published examples from Mansuripur \cite{Mansuripur1991}: the focal field produced by a uniformly illuminated lens and the return-pupil field after reflection from aluminum. 

For both examples, the auxiliary focusing and reflection calculation is performed independently of the 354330-B prescription, with $\lambda_0=\SI{830}{\nano\metre}$, $\mathrm{NA}=0.50$, $f=6000\lambda_0$, a uniform $x$-polarized pupil, and a $4096\times4096$ array \cite{Mansuripur1991}. The integrated squared-field fractions are
\begin{equation}
  \gamma_j=\frac{\iint|E_j|^2\,\mathrm{d} x\,\mathrm{d} y}
  {\iint(|E_x|^2+|E_y|^2+|E_z|^2)\,\mathrm{d} x\,\mathrm{d} y}.
  \label{eq:sup-gamma}
\end{equation}
Here $j\in\{x,y,z\}$, and the fields in \cref{eq:sup-gamma} are evaluated in the focal plane before reflection. The fractions $\gamma_j$ quantify how focusing redistributes the squared electric field among its Cartesian components; they are component norms, not Poynting-flux power fractions. In the benchmark tables, $I_j$ denotes $|E_j|^2$ with the common scale specified in each caption, and $\max I_j$ is its maximum over the evaluated plane or pupil. \Cref{tab:sup-mansuripur-focus} gives the comparison. Matching the dominant $I_x$ peak sets one common intensity scale; the other component peaks are then compared on that scale. Relative differences are absolute deviations divided by the magnitude of the published value.

\begin{table}[H]
\centering
\caption{Focal-plane benchmark against Fig.~3 of Mansuripur \cite{Mansuripur1991}. One global scale is chosen to match the published peak $I_x$.}
\label{tab:sup-mansuripur-focus}
\begin{tabular}{lccc}
\toprule
Metric & Published & Present simulation & Relative difference \\
\midrule
$\gamma_x$ & 0.9367 & 0.9353 & $0.15\%$ \\
$\gamma_y$ & 0.0007 & 0.0007461 & $6.6\%$ \\
$\gamma_z$ & 0.0626 & 0.06392 & $2.1\%$ \\
$\max I_x$ (scaled) & $7.36\times10^{-1}$ & $7.36\times10^{-1}$ & --- \\
$\max I_y$ (scaled) & $1.66\times10^{-4}$ & $1.70\times10^{-4}$ & $2.3\%$ \\
$\max I_z$ (scaled) & $2.50\times10^{-2}$ & $2.48\times10^{-2}$ & $0.9\%$ \\
\bottomrule
\end{tabular}
\end{table}

The second example adds an aluminum reflector, with $n_2=2.75+8.31\mathrm{i}$ at $\SI{830}{\nano\metre}$, and examines the collected return pupil. It therefore tests the crossed field generated by focusing, reflection, and collection together. Here $P_x$ and $P_y$ denote the return-pupil integrals $\iint|E_x|^2\,\mathrm{d} A$ and $\iint|E_y|^2\,\mathrm{d} A$, normalized to the unit input-pupil squared-field integral, with $\mathrm{d}A=\mathrm{d}x_1\,\mathrm{d}y_1$. These integrals quantify the co- and cross-polarized return, while the polarization ellipse also characterizes their relative phase.

The polarization-ellipse orientation $\psi$ is measured from $+x$ toward $+y$, and $\chi$ is the signed ellipticity angle. The convention used here is $\psi=\tfrac12\operatorname{atan2}(2\operatorname{Re}[E_xE_y^*],|E_x|^2-|E_y|^2)$ and $\chi=\tfrac12\arcsin(2\operatorname{Im}[E_xE_y^*]/(|E_x|^2+|E_y|^2))$ for nonzero transverse fields, with $\psi$ undefined for exactly circular polarization. Subscripts $\min$ and $\max$ denote extrema over the return-pupil clear aperture. The return-pupil metrics are summarized in \cref{tab:sup-mansuripur-reflection}.

\begin{table}[H]
\centering
\caption{Aluminum-reflector benchmark against Example~2/Fig.~5 of Mansuripur \cite{Mansuripur1991}. For the final row, one global intensity scale is chosen to match the published peak $I_x$.}
\label{tab:sup-mansuripur-reflection}
\begin{tabular}{lccc}
\toprule
Metric & Published & Present simulation & Relative difference \\
\midrule
$P_x$ & 0.84 & 0.8681 & $3.3\%$ \\
$P_y$ & $1.30\times10^{-4}$ & $1.45\times10^{-4}$ & $12\%$ \\
$\psi_{\max}$ & $0.54^\circ$ & $0.59^\circ$ & $9.3\%$ \\
$\psi_{\min}$ & $-0.54^\circ$ & $-0.59^\circ$ & $9.3\%$ \\
$\chi_{\max}$ & $1.71^\circ$ & $1.79^\circ$ & $4.7\%$ \\
$\chi_{\min}$ & $-1.71^\circ$ & $-1.79^\circ$ & $4.7\%$ \\
$\max I_y$ (scaled) & $2.50\times10^{-11}$ & $3.29\times10^{-11}$ & $32\%$ \\
\bottomrule
\end{tabular}
\end{table}

The dominant focal component and focal peak metrics agree within a few percent. For the return pupil, the integrated and angular metrics differ by $3.3$--$12\%$, while the extremely weak pointwise $I_y$ maximum differs by $32\%$. The absolute returned $P_x$ and the pointwise weak-field maximum are not expected to agree exactly because Mansuripur propagates the reflected field to the objective and then applies finite-aperture truncation, whereas the present reconstruction performs the range projection in \cref{eq:sup-range-projector} without that additional spreading-and-clipping step. The comparison therefore supports the four-lobed crossed-field structure and the scale of integrated polarization conversion, with the quantitative differences shown in the tables.